\documentclass[fleqn,usenatbib]{mnras}

\usepackage{newtxtext,newtxmath}
\usepackage[T1]{fontenc}

\DeclareRobustCommand{\VAN}[3]{#2}
\let\VANthebibliography\thebibliography
\def\thebibliography{\DeclareRobustCommand{\VAN}[3]{##3}\VANthebibliography}

\usepackage{graphicx}
\usepackage{xcolor}
\usepackage{amsmath}
\usepackage{lastpage}

\title[IGM metals from a semi-analytical model]{Predicting the Distribution of Metals in the Intergalactic Medium using a Semi-Analytical Model of Galaxy Formation}

\author[Y. Pan and R. Teyssier]{
Yue Pan$^{1}$\thanks{E-mail: yue.pan@princeton.edu}
and Romain Teyssier$^{1}$
\\
$^{1}$Department of Astrophysical Sciences, Princeton University, Peyton Hall, Princeton, NJ 08544, USA
}

\date{}

\pubyear{2026}

\begin{document}
\label{firstpage}
\pagerange{\pageref{firstpage}--\pageref{LastPage}}
\maketitle

\begin{abstract}
We present a semi-analytical framework for the inhomogeneous enrichment of the intergalactic medium (IGM), applying the \texttt{GRUMPY} regulator model to a \texttt{RAMSES} dark-matter-only simulation. Instead of a fixed metallicity floor, we follow the metals that galaxies eject into supernova-driven wind bubbles, which move with their halos. The IGM metallicity around each halo sets that of the gas accreted by its galaxy. Our model reproduces the large-scale distribution of metals in a hydrodynamical simulation run from the same initial conditions, at a fraction of the computational cost. The gas around a typical halo has about one per cent of the solar metallicity at every redshift. For classical dwarfs ($M_\star\sim10^6$--$10^{10}\,M_\odot$), our patchy IGM metallicity raises the mass--metallicity relations slightly but systematically compared with a uniform pre-enrichment, most for the smallest galaxies. At $z=0.45$, our mock Lyman-$\alpha$ absorbers contain metals at least as often as the observed ones, but none of our wind models produces the most metal-rich absorbers or the metal-rich gas of the hydrodynamical simulation. Because our bubbles spread the metals of each galaxy evenly, they lack the metal-rich circumgalactic gas that these absorbers most likely probe. The missing metal-rich gas may also come from outflows driven by active galactic nuclei, which \texttt{GRUMPY} does not include. An independent Monte Carlo model reproduces the range and main peak of the IGM metallicity distribution, showing that it is mostly set by galactic outflows and halo statistics.
\end{abstract}


\section{Introduction}
Metals are produced in galaxies but are not confined to them. Stellar evolution, supernovae and feedback-driven winds continuously carry enriched material from the interstellar medium (ISM) into the circumgalactic medium (CGM) and the intergalactic medium (IGM), which ties the chemical evolution of galaxies to the large-scale cosmic web. A full account of the cosmic metal budget must therefore include the metals in the diffuse gas outside galaxies, as well as those locked in stars and in the gas of galaxies \citep{Fukugita.etal.1998, Wiersma.etal.2011, Madau.Dickinson.2014, McQuinn.2016, Peroux.Howk.2020, Deepak.etal.2025}.

It is still not clear where the ejected metals go, and how they are distributed in space and time. A large fraction is expected to end up in low-density gas around and between halos, where it is difficult to observe directly and is only partly constrained by absorption-line measurements \citep{Aguirre.etal.2001, Schaye.etal.2003, Simcoe.etal.2004, Songaila.2005, Danforth.etal.2016, Davies.etal.2018, Telikova.etal.2020}. The metallicity of the IGM is therefore an essential part of the global budget of baryons and metals \citep{Fukugita.etal.1998, Peroux.Howk.2020, Deepak.etal.2025}.

Many efficient semi-analytical models simplify this part of the problem. Most of them treat all the gas accreted from the IGM as primordial and metal-free, whatever its location or epoch \citep[e.g.][]{DeLucia.etal.2004, Yates.etal.2013, Henriques.etal.2015, Hirschmann.etal.2016, Lacey.etal.2016}, while others adopt a spatially uniform metallicity floor that does not change with time, to represent the pre-enrichment by Population~III stars \citep{Kravtsov.Manwadkar.2022}. In both cases, the metallicity of the accreted gas does not depend on the local environment or on cosmic time. This is convenient, but it leaves out the patchy enrichment of the IGM, the time needed to transport the metals, the overlap of neighbouring wind bubbles and the dependence of pre-enrichment on the environment. In reality, the outflow of one halo can enrich gas that a different halo accretes later, so the growth of a galaxy depends on the enrichment history of the IGM around it, and not on a universal background value.

Other studies have focused on the large-scale enrichment of the IGM itself, and not on the chemical evolution of individual galaxies. Hydrodynamical simulations have shown that momentum-driven winds efficiently carry metals into the low-density IGM, where they fill a few per cent of the volume and produce a broad, inhomogeneous metallicity field by $z\sim 2$--$3$ \citep{Aguirre.etal.2001, Oppenheimer.Dave.2006, Oppenheimer.Dave.2008, Turner.etal.2016}. Semi-analytical and semi-numerical models have described the spatial distribution of metal-enriched bubbles, their filling factors, and how pre-enrichment suppresses the formation of low-mass galaxies \citep{Madau.etal.2001, Scannapieco.etal.2002, Yamaguchi.etal.2023}. Analytical models have also shown that the metallicity of the inflowing gas sets the normalization of the mass--metallicity relation of galaxies, which links the pre-enrichment of the IGM directly to observable properties of galaxies \citep{Dave.etal.2012, Lilly.etal.2013, Peng.Maiolino.2014}. Together, these studies show that a complete model of the chemical evolution of galaxies must follow the spatial distribution of metals in the IGM, which most modern semi-analytical models still do not do.

Metal flows are therefore non-local. The metallicity of a galaxy depends on its own star formation and outflows, and also on the metallicity of the gas that it accretes, which depends on the nearby sources, on the trajectories of halos and on the enrichment history of the region. To follow this loop, a model must evolve the galaxies and the metallicity of their environment together, so that the metals carried out by outflows reach the environment and can be accreted again later as enriched gas.

In this work, we build such a model. We couple a \texttt{RAMSES} \citep{Teyssier.2002} dark-matter-only (DMO) simulation to the \texttt{GRUMPY} semi-analytical model \citep{Kravtsov.Manwadkar.2022,Manwadkar.Kravtsov.2022} and evolve a three-dimensional Eulerian metallicity grid on the fly. Instead of imposing a spatially uniform IGM metallicity $Z_{\rm IGM}$, we follow (i) the production of metals in galaxies, (ii) the ejection of gas and metals by winds, (iii) their deposition and transport on the grid, and (iv) the local re-accretion of enriched gas by halos. This closes the loop between galaxies and the IGM, while keeping the speed and flexibility of a semi-analytical approach.

The physical idea behind this work is simple. When galaxies eject metals through winds, these metals must go somewhere, and a large part of them ends up in the diffuse IGM \citep{Aguirre.etal.2001, Oppenheimer.Dave.2006, Wiersma.etal.2011}. Measuring or predicting the metallicity distribution of the IGM is therefore needed to infer the total metal budget of the Universe, and a model that connects the evolution of galaxies to absorber statistics, pre-enrichment and the cosmic metal budget must follow this redistribution of metals.

The paper is organized as follows. Section~\ref{sec:sim} describes the simulation set-up, the construction of the halo catalogue and the \texttt{GRUMPY} pipeline. Section~\ref{sec:Zgrid} introduces our patchy metal enrichment model, including the ejection and transport of metals and their re-accretion by galaxies. Section~\ref{sec:results} presents our main results on the enrichment of the IGM, the effect of the environment on galaxies, and a comparison of mock absorbers along lines of sight (LOS) with observations. Section~\ref{sec:discussions} builds an analytical counterpart of the model to interpret and check these results. Section~\ref{sec:summary} summarizes our main findings.

\section{Simulation Set-up}\label{sec:sim}

\subsection{RAMSES Overview} \label{sec:ramses}
We use two cosmological simulations of the same periodic box of side $L_{\rm box} = 25\,{\rm cMpc}/h$, run with \texttt{RAMSES}\footnote{\url{https://bitbucket.org/rteyssie/ramses/src/master/}} \citep{Teyssier.2002} from the same initial conditions: a dark-matter-only (DMO) simulation, used to build the halo catalogue and merger trees of our semi-analytical model, and a hydrodynamical simulation of the \texttt{RAMSES} suite of the CAMELS project \citep{Villaescusa-Navarro.etal.2021}, used for comparison. Both employ the fiducial CAMELS $\Lambda$CDM cosmology, with total matter density $\Omega_{\rm m,0} = 0.3$, dark energy density $\Omega_{\Lambda,0} = 0.7$, baryon density $\Omega_{\rm b} = 0.049$, amplitude of the matter power spectrum $\sigma_8 = 0.8$, Hubble constant $H_0 = 100\,h\,{\rm km\,s^{-1}\,Mpc^{-1}}$ with $h = 0.6711$, and spectral index $n_s = 0.9624$. The initial conditions were generated at $z=127$ with \texttt{MonofonIC} \citep{Hahn.etal.2021, Michaux.etal.2021}, using second-order Lagrangian perturbation theory and a transfer function computed with \texttt{CLASS} \citep{Blas.etal.2011}.

In the hydrodynamical simulation, gas heating from a uniform UV background is applied following reionization at $z_{\mathrm{reion}} = 10$, as outlined by \citet{Haardt.Madau.1996}. Gas cools down to $10^4 \, \mathrm{K}$ via collisional processes of hydrogen and helium, with additional contributions from metals using rates provided by \citet{Dopita.Sutherland.1996}. Cooling at lower temperatures is also included, using a simple model calibrated on \texttt{Cloudy} \citep{Ferland.etal.1998}. Star formation is triggered in regions where the gas number density exceeds $n_0 = 0.1 \, \mathrm{H \, cm^{-3}}$, following a Schmidt relation: $\dot{\rho}_{\ast} = \epsilon_{\ast} \rho_g / t_{\mathrm{ff}}$, where $\dot{\rho}_{\ast}$ represents the star formation rate density, $\rho_g$ is the gas mass density, $\epsilon_{\ast} = 0.02$ is the star formation efficiency per free-fall time, and $t_{\mathrm{ff}}$ denotes the gas free-fall time. Stellar feedback includes the release of mass, energy and metals by stellar winds and by Type Ia and core-collapse supernovae.

The hydrodynamical simulation also includes the formation and growth of black holes (BHs), which can accrete gas at a Bondi rate capped at the Eddington limit and merge if they form a sufficiently close binary. Energy is released by BHs in two modes: a heating (or ``quasar'') mode when the accretion rate exceeds one per cent of the Eddington limit, and a jet (or ``radio'') mode when it falls below this threshold. Each mode's efficiency is calibrated to match observed BH--galaxy scaling relations at $z = 0$ \citep{Dubois.etal.2012}.

Both simulations follow $256^3$ dark matter particles; in the DMO simulation, the particle mass is $m_{\rm dm} = \Omega_{\rm m,0}\,\rho_{\rm crit,0}\,L_{\rm box}^3/256^3 \approx 1.2\times10^8\,M_\odot$, where $\rho_{\rm crit,0} = 3H_0^2/(8\pi G)$ is the critical density of the Universe at $z = 0$. The coarse $256^3$ grid is adaptively refined using a quasi-Lagrangian criterion: a cell is refined if it contains more than eight dark matter particles, or if its baryonic mass exceeds eight times the initial dark matter mass resolution.

\subsection{Merger Tree and Mass Accretion History} \label{sec:MAH}
The first step towards generating a mock galaxy catalogue is to construct a halo catalogue. For this purpose, we need accurate positions of all the halos in the simulation. The clump finder built into \texttt{RAMSES}, \texttt{PHEW} \citep[Parallel HiErarchical Watershed,][]{Bleuler.etal.2015}, finds density peaks and associated regions in the 3D density field by performing watershed segmentation. It then merges substructures based on the saddle-point topology in two steps: first, it merges noise-level density fluctuations; second, it merges the finest substructures hierarchically into larger connected regions. In our DMO simulation, \texttt{PHEW} operates directly on the dark matter density field.

To link the halos across snapshots, we need a merger tree algorithm that follows the evolution of halos in time and space. The \texttt{ACACIA} algorithm \citep{Ivkovic.Teyssier.2022} builds dark matter halo merger trees on the fly within the \texttt{RAMSES} adaptive mesh refinement (AMR) code. Unlike traditional post-processing tree builders, \texttt{ACACIA} runs during the simulation and works directly with the particle data in memory, which avoids expensive I/O. Halos and subhalos are identified with the \texttt{PHEW} watershed-based finder, and clumps are linked across snapshots by tracking their most bound particles.

The \texttt{ACACIA} algorithm assigns unique progenitor--descendant links by maximizing a merit function based on the number of tracer particles shared by clumps in consecutive snapshots. This tracer-based approach keeps the merger trees robust against numerical artefacts such as fragmentation and temporary over-merging. \texttt{ACACIA} also stores the orphan particles of disrupted substructures, so that progenitor--descendant links can be recovered across non-consecutive snapshots. The mass assembly histories of halos and of their substructure are therefore preserved even when an object temporarily falls below the clump-detection threshold. Validation tests show that the resulting merger trees are of similar quality to those of widely used post-processing tools such as \texttt{Rockstar} \citep{Behroozi.Wechsler.Wu.2013, Behroozi.etal.2013} and \texttt{VELOCIraptor} \citep{Elahi.etal.2019}, while \texttt{ACACIA} runs in parallel with MPI and works in memory. This makes it well suited to building merger histories in very large cosmological simulations and to coupling DMO runs to semi-analytical models of galaxy formation.

For each simulation snapshot, \texttt{ACACIA} produces a merger tree linking all halos identified by \texttt{PHEW}. In our analysis, we follow every halo that reaches a mass of $10^{10}\,M_\odot$ and appears in at least five snapshots, including the halos that merge into a larger one before $z=0$, because their galactic winds also enrich the IGM. We follow only the main progenitor branch of each halo. When two halos merge into a single descendant, the more massive progenitor is taken as the main branch, and its mass is recorded in the halo mass accretion history. The history of the less massive halo ends at the merger. Each halo thus has a single, well-defined mass history for the galaxy formation model.

Some subhalos pass through a larger host halo and are not identified as distinct objects for several consecutive snapshots before they re-emerge. A merger tree can then wrongly classify such a subhalo as permanently merged, and as newly formed when it reappears. \texttt{ACACIA} avoids this by tracking the most bound particle of merged clumps, so that progenitor--descendant links can be restored across non-adjacent snapshots. These non-consecutive links, called ``jumpers'', keep the halo growth histories continuous and allow orphan galaxies to be followed while they are temporarily disrupted. In our post-processing, we identify these jumpers and interpolate the halo mass across the missing snapshots, so that the mass accretion histories stay continuous.

As a final check of the merger trees, we made movies that follow the positions and masses of the main progenitor halos across snapshots, and verified by eye that the halos are correctly identified and linked over time. After these selections and checks, our final sample contains 12{,}381 halo mass accretion histories, of which 7198 reach $z=0$ and 5183 end earlier, almost all of them in a merger. They are the input for our modelling of galaxy formation and IGM enrichment.

\subsection{GRUMPY Overview} \label{sec:grumpy}
Running full cosmological hydrodynamical simulations with \texttt{RAMSES} is computationally expensive, particularly at the resolution required to resolve low-mass halos and their internal structure. Such simulations treat gas dynamics, star formation and feedback consistently, but their high cost limits the number of realizations and environments that can be explored.

In contrast, DMO simulations are much cheaper to run and provide large halo catalogues and well-resolved merger trees, as described in the previous section. They do not, however, include the hydrodynamical processes needed to model the formation and evolution of galaxies. We therefore couple the halo catalogues and merger trees of our \texttt{RAMSES} DMO simulation to the semi-analytical galaxy formation model \texttt{GRUMPY}. The halo finder and the merger tree provide accurate halos and mass assembly histories, and \texttt{GRUMPY} models baryonic processes such as gas accretion, star formation and feedback with calibrated prescriptions. Running \texttt{GRUMPY} on a \texttt{RAMSES} DMO simulation costs far less than a full hydrodynamical simulation and still gives realistic galaxy catalogues.

The default \texttt{GRUMPY} model was calibrated on the population of dwarf galaxies around the Milky Way, using tracks of halos from the Caterpillar suite of $N$-body simulations \citep{Griffen.etal.2016}, which simulated 32 Milky Way-sized halos.\footnote{The Caterpillar project website can be found at \url{https://www.caterpillarproject.org}.} \citet{Manwadkar.Kravtsov.2022} used the highest-resolution set of simulations, LX14, to maximize the size of their galaxy sample. The halo tracks were produced by a modified version of the \texttt{Rockstar} halo finder \citep{Behroozi.Wechsler.Wu.2013} and the \texttt{Consistent Trees} code \citep{Behroozi.etal.2013}. As shown by \citet[][see their figure~1]{Manwadkar.Kravtsov.2022}, the subhalo peak mass function in the LX14 simulations is complete at $\mu=M_{\rm peak}/M_{\rm host} \gtrsim 4 \times 10^{-6}$ or $M_{\rm peak} \approx 4 \times 10^{6}\,M_\odot$ for the host halo mass $M_{\rm host}\approx 10^{12}\, M_\odot$, even in the innermost regions of the host ($r < 50$ kpc). This degree of completeness is sufficient to model the full range of luminosities observed in Milky Way satellites, since the faintest ultra-faint dwarfs (UFDs) are hosted in halos of $M_{\rm peak}\gtrsim 10^7\, M_\odot$ in their model \citep[][]{Kravtsov.Manwadkar.2022,Manwadkar.Kravtsov.2022}.

The \texttt{GRUMPY} galaxy formation model \citep{Kravtsov.Manwadkar.2022} was built on the halo mass evolution tracks of the Caterpillar suite and is based on a regulator-type framework of galaxy formation \citep[e.g.][]{Krumholz.Dekel.2012,Lilly.etal.2013,Feldmann.2013}. It solves a system of coupled differential equations for the main properties of each galaxy. The model includes UV heating after reionization, the suppression of gas accretion onto low-mass halos, galactic outflows, a model for the gaseous disc and its size, the molecular hydrogen mass and star formation. The model also accounts for the evolution of the half-mass radius of the stellar distribution. The galaxy model parameters used in this study are identical to those in the fiducial model of \citet{Manwadkar.Kravtsov.2022}.

\begin{figure*}
    \centering \includegraphics[width=\textwidth]{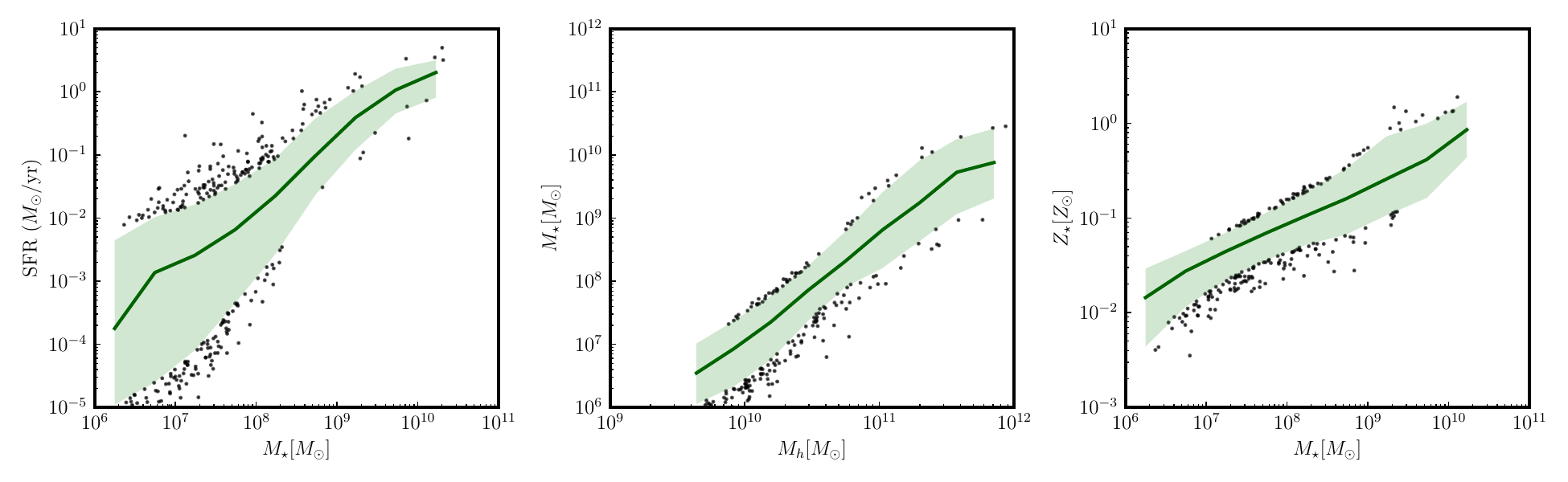}
    \caption{SFR--stellar mass (left), stellar mass--halo mass (middle), and stellar metallicity--stellar mass (right) relations of our sample of 7198 galaxies at $z=0$, obtained with the \texttt{RAMSES} DMO simulation and the default \texttt{GRUMPY} model. The green line is the median relation with 2$\sigma$ uncertainty as a light band and 2$\sigma$ outliers as black points.}
    \label{fig:grumpy_relations}
\end{figure*}

\citet[][]{Kravtsov.Manwadkar.2022} and \citet{Manwadkar.Kravtsov.2022} showed that \texttt{GRUMPY} reproduces a wide range of observed properties of the satellite galaxies of the Milky Way, including the star formation rate (SFR)--stellar mass relation, the stellar mass--metallicity relation, the colour--magnitude relation, and the luminosity function and radial distribution of the satellites. \texttt{GRUMPY} is therefore well calibrated for modelling the formation and evolution of low-mass galaxies.

In this work, we use \texttt{GRUMPY} to generate galaxy catalogues in cosmological volumes from the halo mass accretion histories of DMO simulations. Because the model is calibrated mainly on the dwarf galaxies of the Milky Way, its prescriptions are most reliable at low masses. For massive systems with $M_h \gtrsim 10^{12}\,M_\odot$, the stellar mass--halo mass relation becomes increasingly uncertain, because processes that the model does not include, such as feedback from active galactic nuclei (AGN), are expected to dominate.

The lack of AGN feedback also matters for the metals in the IGM. Because galaxies above $M_\star\simeq10^9\,M_\odot$ no longer drive winds in \texttt{GRUMPY} (Section~\ref{sec:metal_ejection}), the 65 galaxies in halos above $10^{12}\,M_\odot$, which hold 20 per cent of the stars at $z=0$, account for only 1.4 per cent of the metals ejected into the IGM in our model. In hydrodynamical simulations, the cosmic distribution of metals is very sensitive to AGN feedback \citep{Wiersma.etal.2011}, and the hydrodynamical simulation that we compare with includes it (Section~\ref{sec:ramses}). We nevertheless adopt the default \texttt{GRUMPY} parameters for our sample, and we treat $K$, which sets the sizes of the bubbles and is tuned to the hydrodynamical simulation (Section~\ref{subsec:wind_radius}), as an effective parameter that partly stands in for AGN feedback. The missing AGN-driven outflows may contribute to the lack of metal-rich gas in our model (Sections~\ref{sec:enriched_igm} and \ref{sec:mock_los}). Applications to denser environments, such as galaxy clusters or filaments, where massive galaxies are more common, will require adding AGN feedback to the model, together with its effect on the stellar mass--halo mass relation, on the metals ejected into the IGM and on related observables.

\subsection{Generating the Galaxy Catalogue} \label{sec:gal_cat}
We combine the halo catalogue of the \texttt{RAMSES} DMO simulation with the \texttt{GRUMPY} model to create a mock galaxy catalogue. The 12{,}381 halo histories of Section~\ref{sec:MAH} are run through \texttt{GRUMPY} with its fiducial parameters. A galaxy stops evolving when its halo merges into a larger one, so the catalogue contains 7198 galaxies at $z=0$. \texttt{GRUMPY} supplies gas to the larger halo in proportion to its growth in mass, which includes the mass gained in the merger. The gas that the merged galaxy accreted earlier is therefore counted twice. This concerns at most about a fifth of the gas accreted by the galaxies that survive to $z=0$.

Figure~\ref{fig:grumpy_relations} shows the stellar mass--halo mass (SMHM) relation, SFR--stellar mass, and mass--metallicity relations for galaxies generated using our \texttt{RAMSES} + \texttt{GRUMPY} pipeline. To test convergence with the number of snapshots, we tried 250, 100 and 50 snapshots. The SMHM relations agree very well, and we adopt 50 snapshots. The other metallicity relations, such as the gas metallicity--stellar metallicity relation, also follow the median observed trends. Our pipeline can therefore generate realistic mock galaxy catalogues without expensive hydrodynamical simulations.

\section{Metallicity of the IGM using GRUMPY}\label{sec:Zgrid}
Semi-analytical models usually treat the gas accreted from the IGM as metal-free, or give it a spatially uniform metallicity floor that does not change with time. The default \texttt{GRUMPY} model has a metallicity floor of $Z_{\rm floor} = 10^{-3}\,Z_\odot$, where $Z_\odot$ is the mass fraction of metals (metallicity) in the Sun, with the canonical value 0.0196 \citep[e.g.][]{von.Steiger.etal.2016}. This floor is adopted by the original \texttt{GRUMPY} paper \citep{Kravtsov.Manwadkar.2022} and is motivated by the pre-enrichment of the IGM by Population~III stars, which are expected to have seeded the intergalactic medium with a nearly universal metallicity at this level before Population~II stars formed in large numbers. This approximation is convenient, but it ignores how unevenly galactic outflows, halo motions and hierarchical structure formation enrich the IGM. To include these effects while keeping the efficiency of a semi-analytical approach, we evolve a three-dimensional metallicity field of the IGM on the fly, together with the galaxies of \texttt{GRUMPY}.

We explore two choices for the metallicity floor of our Eulerian IGM grid. The first is a floor of $\log(Z/Z_\odot)=-3$ (throughout this paper, $\log$ denotes the decimal logarithm), the original \texttt{GRUMPY} default, motivated by Population~III pre-enrichment. This floor is uncertain, because the yields of Population~III stars and the amount of early IGM enrichment are poorly constrained. We use it for comparison in Figures~\ref{fig:camels_grumpy_stack}--\ref{fig:ambientZ_distribution_evolution}. The second choice has no metallicity floor, apart from a minimal numerical floor that prevents floating-point underflow. It lets us follow the low-metallicity tail of the distribution, which represents gas in diffuse voids that has received almost no metals. We present the results without a metallicity floor from Section~\ref{sec:zigm_impact} onward.

Our model follows the production of metals in galaxies, their ejection by winds, their transport through the IGM as halos move through the cosmological volume, and their re-accretion onto galaxies, which may be an important feedback loop. In the following, we describe each part of the model and how the parts are combined in the numerical pipeline.

\subsection{Metal Production and Ejection from Galaxies}\label{sec:metal_ejection}

Stars forming within galaxies synthesize heavy elements, a fraction of which are expelled into the surrounding medium through stellar winds and supernova-driven outflows. In \texttt{GRUMPY}, the production of metals is computed during the time integration of the baryonic evolution of each halo.

\texttt{GRUMPY} solves for each galaxy a system of ordinary differential equations (ODEs) describing the evolution of the gas and metal budget. The instantaneous gas mass outflow rate is parameterized using a mass-loading factor $\eta_{\rm wind}$ multiplying the SFR. Following \citet{Kravtsov.Manwadkar.2022}, the mass-loading factor is the decreasing power law in stellar mass measured in the FIRE simulations by \citet{Muratov.etal.2015}, modified by subtracting a constant $\eta_c$ so that $\eta_{\rm wind}$ vanishes for massive galaxies, and capped at $\eta_{\rm wind}\le 2000$:
\begin{equation}
\eta_{\rm wind}(M_\star) \;=\;
\min\!\left[\,2000,\ \max\!\left(0,\ \eta_{\rm norm}\left(\dfrac{M_\star}{\eta_{\rm mass}}\right)^{\eta_{\rm power}}
-\eta_c\right)\right],
\label{eq:eta_wind}
\end{equation}
where $\eta_{\rm norm}$, $\eta_{\rm mass}$, $\eta_{\rm power}$, and $\eta_c$ are model parameters; the values used in this work are $\eta_{\rm norm}=1.8$, $\eta_{\rm mass}=10^{10}\,M_\odot$, $\eta_{\rm power}=-0.4$ (written as $-\eta_p$ in Section~\ref{sec:wind_sensitivity}) and $\eta_c=4.5$. With these values, $\eta_{\rm wind}$ decreases from $\simeq70$ at $M_\star=10^{6}\,M_\odot$ to zero at $M_\star\simeq10^{9}\,M_\odot$, so that more massive galaxies drive no winds and eject no metals in our model, while the cap of 2000 is reached only for $M_\star$ of a few hundred $M_\odot$. In massive galaxies, outflows can also be driven by AGN, which \texttt{GRUMPY} does not include, while the hydrodynamical simulation that we compare with does (Section~\ref{sec:grumpy}). The sensitivity of our results to $\eta_{\rm norm}$ and $\eta_p$ is explored in Section~\ref{sec:wind_sensitivity}.

Given $\eta_{\rm wind}$, the instantaneous gas outflow rate is
\begin{equation}
\dot{M}_{\rm out} \;\equiv\; \frac{{\rm d}M_{g,\rm out}}{{\rm d}t} \;=\; \eta_{\rm wind}\,\mathrm{SFR},
\label{eq:mdot_out}
\end{equation}
so that the expelled gas mass over a finite interval $\Delta t$ is
\begin{equation}
\Delta M_{g,\rm out} \;=\; \int_{t}^{t+\Delta t}\eta_{\rm wind}(t')\,\mathrm{SFR}(t')\,{\rm d}t',
\label{eq:dMout}
\end{equation}
where $\Delta t$ is one of the common time intervals over which all galaxies are advanced in lockstep in the coupled pipeline (Section~\ref{sec:coupling}). The cumulative outflow mass $M_{g,\rm out}$ of Equation~\eqref{eq:mdot_out} is carried as an additional variable of the ODE system, so that the gas mass ejected during an interval is simply its increment between the beginning and the end of the interval, which evaluates Equation~\eqref{eq:dMout} to the accuracy of the ODE solver.

The ejected gas is assumed to carry the instantaneous metallicity of the interstellar medium, $Z_g=M_{Z,g}/M_g$, so that the metal mass outflow rate is
\begin{equation}
\dot M_{Z,\rm out} \;=\; Z_g\,\dot M_{\rm out} \;=\; \eta_{\rm wind}\,Z_g\,\mathrm{SFR},
\label{eq:mdotZ_out}
\end{equation}
and the metal mass ejected during an interval is $\Delta M_{Z,\rm out}=Z_g\,\Delta M_{g,\rm out}$, with $Z_g$ evaluated at the end of the interval. Instead of going into a global, uniform reservoir, the metal mass ejected during each timestep, $\Delta M_{Z,\rm out}$, is passed directly to the IGM enrichment module. The ejected metals therefore follow the star formation history of each galaxy, while their transport and mixing are treated separately from the evolution of the galaxy.

\subsection{Metal Enrichment via Supernova-Driven Winds}
\label{subsec:wind_radius}

Once metals are ejected from a galaxy, galactic winds distribute them into the surrounding IGM. To connect the enrichment of the IGM by winds to the evolving galaxy population, we adopt the momentum-conserving, supernova-driven wind model described in section~4.1 of \citet{Pan.etal.2025}. In this model, supernovae inject a total momentum $P_{\rm SN,tot}$ into a swept-up shell of ambient IGM gas of density $\rho_0$. For a spherical wind that conserves momentum, the time derivative of the wind radius, $R_{\rm wind}$, has the simple form
\begin{equation}
\dot{R}_{\rm wind} = \frac{1}{4}\left(\frac{3P_{\rm SN,tot}}{\pi\rho_0}\right)^{1/4} t^{-3/4},
\end{equation}
where $P_{\rm SN,tot} \;=\; N_{\rm SN}\,P_{\rm SN}\,K$ is the total supernova momentum injection for each galaxy. $P_{\rm SN}=10^5\,M_\odot\,{\rm km\,s^{-1}}$ is the injection of momentum per supernova, $N_{\rm SN} \;\simeq\; M_\star / 100\,M_\odot$ is the number of supernovae, and $K$ is a free parameter that scales the momentum of the wind. We tune $K$ so that the sharp-edge run (Section~\ref{sec:eulerian_igm}) has the same volume fraction enriched above $\log(Z/Z_\odot)=-2.8$ at $z=0$ as the hydrodynamical simulation, 28.1 per cent. This gives $K=5$, which we use in all runs. The two therefore agree on this volume fraction by construction, and Appendix~\ref{sec:appendix_wind_K} shows how our results change with $K$. Because $K$ is calibrated in this way, it absorbs the simplifications of our model, and its value can be larger than unity. Since \texttt{GRUMPY} has no AGN feedback, while the hydrodynamical simulation does, $K$ also partly absorbs the effect of AGN feedback on the enriched volume (Section~\ref{sec:grumpy}). For the IGM density we use the mean cosmic baryon density, $\rho_0=\Omega_{\rm b}\rho_{\rm crit,0}\approx4.1\times10^{-31}\,{\rm g\,cm^{-3}}$ in the cosmology of our simulations \citep{Fukugita.etal.1998}. In principle, the expansion of the wind stops when the shell speed drops below the IGM sound speed $c_0$, at
\begin{equation}
t_{\rm stop} \;=\; (4c_0)^{-4/3}\left(\frac{3\,P_{\rm SN,tot}}{\pi\,\rho_0}\right)^{1/3},
\label{eq:tstop}
\end{equation}
where $c_0 \approx 2.63\times10^6\,{\rm cm\,s^{-1}}$ in the IGM \citep{Pan.etal.2025}. We do not stop the expansion in our runs. At $z=0$ the shells of 39 per cent of our galaxies (almost all of them with $M_\star\lesssim10^8\,M_\odot$) are slower than $c_0$, but these galaxies hold only 6 per cent of the summed bubble volume.

Since the supernovae explode as the stars form, the momentum grows with the stellar mass, $P_{\rm SN,tot}(t)\propto M_\star(t)$, and integrating the momentum equation of the shell gives $R_{\rm wind}^4=3\int_0^t P_{\rm SN,tot}(t')\,{\rm d}t'/(\pi\rho_0)$. The wind radius of a galaxy is therefore
\begin{align}
R_{\rm wind}(M_\star)
= \left[\frac{3}{\pi\rho_0}\,
\left(\frac{M_\star}{100\,M_\odot}\right) P_{\rm SN}\,K\;
t_{\rm eff}\right]^{1/4},
\label{eq:Rwind_Mstar}
\end{align}
where $t_{\rm eff}=M_\star(t)^{-1}\int_0^t M_\star(t')\,{\rm d}t'$ is the stellar-mass-weighted age of the galaxy, integrated along its track.
At each timestep, Equation~\eqref{eq:Rwind_Mstar} gives the comoving size of the region over which a galaxy spreads its ejected metals. More massive galaxies inject more supernova momentum and therefore make larger bubbles, while low-mass galaxies enrich smaller volumes. This also applies to galaxies above $M_\star\simeq10^9\,M_\odot$, whose winds have stopped (Section~\ref{sec:metal_ejection}). Their supernovae no longer eject metals, but in our model they still add momentum to the shell, so the bubbles keep growing and the metals ejected earlier become more dilute. For example, a galaxy with $M_\star=3\times10^{10}\,M_\odot$ and $t_{\rm eff}=6$ Gyr, typical for this mass at $z=0$ in our runs, has $R_{\rm wind}\approx3.5$ comoving Mpc. The density $\rho_0$ is the mean baryon density at $z=0$, which is also the mean comoving density at any redshift, so $R_{\rm wind}$ is a comoving length. We give all lengths of our IGM model in comoving units and without the factor $h$, unless stated otherwise.

\subsection{Metal Distribution in Supernova-Driven Bubbles}\label{sec:eulerian_igm}

We model the metal distribution in the IGM using a three-dimensional Cartesian grid that stores both gas mass and metal mass in each cell. On this Eulerian grid, the metals of many halos can overlap freely, and we do not need to follow individual fluid elements with tracer particles or a more complex description of the fluid. The grid has $256^3$ cells and covers the whole simulation box ($25\,{\rm cMpc}/h$ on a side), so a cell is $L_{\rm cell}\approx97.7\,{\rm ckpc}/h$ wide, or 146 comoving kpc.

At the start of a run, every cell receives the same gas mass,
\begin{equation}
M_{\rm gas,cell}=\Omega_{\rm b}\,\rho_{\rm crit,0}\,L_{\rm cell}^3\approx1.9\times10^7\,M_\odot,
\label{eq:Mgas_cell}
\end{equation}
where $L_{\rm cell}$ is the comoving size of a cell. The gas therefore starts at the cosmic mean density everywhere. It is not initialized from the dark matter density, and it does not follow the growth of structure. The only gas that we add later is the gas ejected by the galaxies, which is spread over each bubble with the same kernel as its metals. We choose a uniform density to be consistent with our wind model, in which the shells also expand through gas of the mean density (Section~\ref{subsec:wind_radius}).

When two bubbles overlap, we simply add their metal masses in the overlapping region. A better model might recompute a single bubble radius from the total stellar mass of the two galaxies, because our wind model is momentum-driven and the supernova momenta of two nearby galaxies should roughly add up. Since $R_{\rm wind} \propto M_\star^{1/4}$ (Equation~\eqref{eq:Rwind_Mstar}), the radius of the combined bubble would then follow from the summed stellar mass. We leave this to future work, because it requires a careful definition of when two or more galaxies are close to each other.

In our current implementation, each halo therefore enriches the grid independently, and the metal masses of overlapping bubbles add up. This keeps the model simple, conserves the metals exactly and needs no ad hoc criterion for merging bubbles. Because the grid stores extensive quantities (gas mass and metal mass), adding them in overlapping cells gives the correct total metal content even in highly clustered environments, where many galaxies enrich the same region of the IGM.

We deposit the metals with spherically symmetric kernels that represent our wind bubbles. The simplest choice is a radial top-hat, or ``sharp-edge'', kernel, which distributes the metals uniformly inside the bubble radius $R_{\rm wind}$ and deposits none outside. The code also implements a Gaussian profile and a ``diffusion-edge'' kernel, in which the sharp boundary of the top-hat is smoothed over a diffusion length $D$, as described below. The kernel is selected in the configuration file. In this paper we use the sharp-edge and the diffusion-edge kernels. The enrichment kernel is denoted $\mathcal{K}(r)$ and is normalized so that $\int_0^{\infty} \mathcal{K}(r)\,4\pi r^2\,{\rm d}r = 1$. For the diffusion-edge kernel,
\begin{equation}
\mathcal{K}(r) = \frac{\mathcal{K}_0}{1+\exp\left[(r-R_{\rm wind})/D\right]},
\label{eq:fermi_kernel}
\end{equation}
where $\mathcal{K}_0$ is set by the normalization. This is a Fermi--Dirac (logistic) function of radius. It is flat deep inside the bubble, equals half of its central value at $r=R_{\rm wind}$, drops from 90 to 10 per cent of the central value over $\simeq4.4\,D$ around $R_{\rm wind}$, and decays exponentially outside. The reason for this choice is that the metallicity of a sharp-edge kernel jumps at the bubble boundary, which is not physical. Diffusion and turbulent mixing between the wind-swept shell and the ambient IGM smear an initially sharp interface over a distance $D\sim\sqrt{\kappa t}$, where $\kappa$ is an effective diffusion coefficient. When the interface is locally planar, i.e. for $D\ll R_{\rm wind}$ (for $D=50$~kpc, the value adopted below, Equation~\eqref{eq:Rwind_Mstar} gives $R_{\rm wind}\gtrsim4D$ for $M_\star\gtrsim10^{6}\,M_\odot$), diffusion turns an initially sharp step in metal density at $R_{\rm wind}$ into the error-function profile $\tfrac{1}{2}\,{\rm erfc}\!\left[(r-R_{\rm wind})/(2\sqrt{\kappa t})\right]$. The Fermi--Dirac function of Equation~\eqref{eq:fermi_kernel} has a very similar shape, a smooth step of width $\sim D$ centred on $R_{\rm wind}$, and differs only in the far tail, which is exponential instead of Gaussian. We use it as a simple one-parameter approximation to the diffused edge. We do not derive $D$ from a physical diffusion coefficient, and we do not let it grow with the age of the bubble. It is a single free parameter of the model, fixed for all bubbles and times. As shown in Figure~\ref{fig:Z_distribution_evolution} and in Section~\ref{sec:analytical_stats}, the smooth edge fills the low-metallicity tail of the $Z_{\rm IGM}$ distribution, which the sharp-edge kernel cuts off, and smooths out the discrete peaks of the sharp-edge distribution.

In practice, the kernel is discretized on the grid by evaluating its value at the centre of each affected cell and renormalizing the resulting weights so that the total deposited metal mass exactly equals the metal mass of the bubble (Section~\ref{sec:bubbles}). The affected cells are found by a radius search around the galaxy position, using the $k$-d tree of cell centres described in Section~\ref{sec:sampling_igm}. For the sharp-edge kernel the search radius is $R_{\rm wind}$. For the diffusion-edge kernel, the kernel has a non-zero tail beyond $R_{\rm wind}$, so the search is extended to a probing radius $R_{\rm probe} = R_{\rm wind} + N_\sigma \cdot D$, where $D$ is the diffusion length scale and $N_\sigma$ is the number of diffusion lengths beyond the wind radius to search. Both parameters can be set in the configuration file. The defaults are $D = 50$ comoving kpc and $N_\sigma = 8$, so the probing radius exceeds $R_{\rm wind}$ by 400 comoving kpc. At $r=R_{\rm probe}$ the kernel has fallen to $(1+e^{N_\sigma})^{-1}\approx3\times10^{-4}$ of its interior value, so cutting the tail there has a negligible effect on the deposited mass. The probing radius sets the low-metallicity end of the $Z_{\rm IGM}$ distribution, because a larger $R_{\rm probe}$ puts a small amount of metals into cells farther from the galaxy, which extends the tail to lower $Z$, into the diffuse, metal-poor IGM. The bulk of the distribution, set by the enriched regions near galaxies, does not depend on this parameter.

We apply periodic boundary conditions, as in the cosmological simulation. When a bubble crosses a boundary of the box, the part of the kernel outside the box is wrapped around and deposited on the opposite side, so no metals are lost or piled up at the edges of the domain.

\subsection{Lagrangian Evolution of the Metal-Enriched Bubbles}\label{sec:bubbles}

Galaxies do not stay in place. As halos orbit within larger structures, merge and respond to the changing gravitational potential, their positions change with time. A model of IGM enrichment must therefore follow the motion of the enriched gas through the intergalactic medium, as well as the production of metals. We model the enrichment of each halo as a persistent metal ``bubble'' that follows its parent halo across snapshots.

For each halo, the model tracks the cumulative mass of metals $M_{Z,h}$ and associated gas $M_{{\rm gas},h}$ that have been ejected into the IGM by galactic winds. These quantities are updated whenever new metals are produced by star formation, and $M_{Z,h}$ is reduced when galaxies re-accrete metals from the bubble (as described at the end of this section). Otherwise they do not change from one timestep to the next. The spatial extent of the bubble is set by the halo's current wind radius $R_{\rm wind}$, which may evolve with stellar mass and time. At any time, the bubble holds the total contribution of the halo to the metallicity of the IGM.

Instead of adding the newly ejected metals to the grid at each timestep, we keep on the grid only the current contribution of each bubble. When a halo moves from position $\mathbf{x}_h(t)$ to $\mathbf{x}_h(t+\Delta t)$, we first subtract the metal and gas masses of its bubble at the old position, and then deposit the full cumulative metal and gas content of the bubble at the new position, with the current kernel and radius. The contribution of each halo is therefore always on the grid exactly once.

Formally, if $\mathcal{K}(\mathbf{x}-\mathbf{x}_h,R_{\rm wind})$ denotes the normalized enrichment kernel, the metal mass density contributed by halo $h$ is
\begin{equation}
\rho_{Z,h}(\mathbf{x}) \;=\; M_{Z,h}\,\mathcal{K}(\mathbf{x}-\mathbf{x}_h,R_{\rm wind}),
\end{equation}
with an analogous expression for the gas mass. When the halo moves, $\rho_{Z,h}$ is removed from the grid at the old position and deposited again at the new one. Because the kernel is normalized, this procedure conserves the metal mass exactly, whatever the motion of the halo, the timestep or the grid resolution.

Depositing small amounts of metals at slightly different positions at every step would instead smear the metals artificially along the orbit of the halo and leave a trail behind it. With our approach, the enrichment follows the current position of each galaxy, not its past trajectory, and the bubbles of different halos add up without being counted twice.

The IGM enrichment module stores, for each halo, the metal mass $M_{Z,h}$ and the gas mass $M_{{\rm gas},h}$ of its bubble, its current radius, and the list of grid cells over which the bubble was last deposited, with the metal and gas masses given to each cell. This list makes the removal exact, because the previous contribution is subtracted cell by cell with the stored values. The Eulerian grid itself does not know which halo enriched which cell, and stores only the sum of all bubbles. Physically, the model assumes that the metals ejected by a galaxy stay with its surroundings on large scales as the galaxy moves through the cosmic web. It ignores the detailed hydrodynamical mixing and any anisotropic transport, but it follows the main effect of halo motion on the distribution of metals, and it is simple and numerically stable.

Our simple model does not follow what happens to the bubbles when two galaxies merge. A merger is a complex process, and it is not clear how the bubbles of the two galaxies should combine, or how the radius of the combined bubble should evolve afterwards. We therefore make the simplest choice. When a halo merges into a larger one, its galaxy stops evolving, but the metals that it has ejected stay in the IGM. We keep its bubble on the grid, with the position and the size that it has at the merger, and other galaxies can still accrete metals from it. We leave a more realistic treatment of merging bubbles to future work.

Galaxies re-accrete part of the ejected metals. The IGM metallicity sampled within the virial sphere of a halo (Section~\ref{sec:sampling_igm}) sets the metallicity of the gas accreted during the interval (and it also acts as a lower bound on the ISM metallicity in the H$_2$-based star-formation prescription of \texttt{GRUMPY}). The galaxy gains a metal mass $Z_{\rm IGM}^{\rm acc}\,\Delta M_{\rm g,in}$, where $\Delta M_{\rm g,in}$ is the gas mass that it accretes during the interval. We remove the same metal mass from the grid, so that every ejected metal is counted only once, either in a galaxy or in the IGM, and the total metal mass is conserved.

These metals are taken from the bubbles that cover the sampled cells. The metal mass of a cell is the sum of the contributions of the bubbles that cover it (Section~\ref{sec:eulerian_igm}), and we record each of these contributions. The galaxy accretes a fraction $f=\Delta M_{\rm g,in}/M_{\rm gas}^{\rm s}$ of the gas in the sampled cells, where $M_{\rm gas}^{\rm s}$ is their total gas mass, and each bubble gives up the same fraction of the metal mass $M_{Z,h}^{\rm s}$ that it holds in these cells. Each bubble therefore loses $f\,M_{Z,h}^{\rm s}$, and these losses add up to the metal mass gained by the galaxy. The loss is subtracted from the total metal mass $M_{Z,h}$ of the bubble, so the bubble loses the same fraction of its metals in every cell that it covers, inside and outside the virial sphere. Because the bubble is deposited again from $M_{Z,h}$ whenever it moves or grows, the removed metals do not reappear. We make this choice for two reasons. First, we treat the bubbles as well mixed, so accretion should not leave a metal-poor hole around the galaxy. Second, most halos sample only one grid cell, which often contains less gas than the galaxy accretes during one interval, so that $f>1$ and the accreted gas must come from a larger region. In that case, a small bubble may hold less metal than its share. It then gives up all its metals, and the rest is taken back from the gas of the accreting galaxy. This concerns less than 2 per cent of the accreted metals.
\subsection{Accreting Metals from the IGM}
\label{sec:sampling_igm}

The IGM metallicity can directly affect the evolution of a galaxy through the metallicity of the gas that it accretes. In our patchy model, this metallicity reflects the enrichment history of the local environment, not a cosmic mean. We therefore sample the IGM metallicity of the grid around each halo.
Our Eulerian grid stores, for each cell, both its total gas mass $M_{\rm gas}$, which is the uniform mass of Equation~\eqref{eq:Mgas_cell} plus the ejected gas, and its total metal mass $M_Z$. We define the local IGM metallicity as the mass-weighted metal fraction,
\begin{equation}
Z_{\rm IGM}(\mathbf{x}) \;=\; \frac{M_Z(\mathbf{x})}{M_{\rm gas}(\mathbf{x})}.
\end{equation}
For each halo at position $\mathbf{x}_h$, the metallicity of accreted gas is computed as a mass-weighted metallicity averaged over a spherical accretion region centred on the halo,
\begin{equation}
Z_{\rm IGM}^{\rm acc}(\mathbf{x}_h) \;=\;
\frac{\sum_{i \in |\mathbf{x}_i-\mathbf{x}_h|<R_{\rm acc}} M_{Z,i}}
     {\sum_{i \in |\mathbf{x}_i-\mathbf{x}_h|<R_{\rm acc}} M_{{\rm gas},i}},
\label{eq:ZIGM_acc}
\end{equation}
where the sums run over all grid cells whose centres lie within the accretion sphere. In practice, we set the accretion radius to the halo virial radius \citep{Wheeler.etal.2025},
\begin{equation}
R_{\rm acc} \;\equiv\; r_{200},
\end{equation}
defined as the radius enclosing a mean overdensity of $200$ times the critical density of the Universe,
\begin{equation}
\bar{\rho}(<r_{200}) \;=\; 200\,\rho_{\rm crit}(z).
\end{equation}
If no cell centre lies within $r_{200}$, which happens for small halos because their $r_{200}$ can be smaller than a grid cell, the accreted gas takes the metallicity of the cell that contains the halo. In our runs this applies only to halos below $10^{11}\,M_\odot$ and to about a fifth of the accreted gas mass. We sample within $r_{200}$ because the gas accreted by a galaxy must first cross the virial radius of its halo, where it can be shock-heated, mixed and enriched by the surrounding circumgalactic medium. The metallicity within $r_{200}$ is therefore a reasonable estimate of the metallicity of the inflowing gas before it cools and settles onto the galaxy. Averaging over this sphere also smooths out the noise of individual cells and includes the enrichment by nearby galaxies and by the large-scale structure around the halo.

We find the grid cells within $R_{\rm acc}$ with a $k$-d tree ($k$-dimensional tree; \citealt{Bentley.1975}) built from the coordinates of the cell centres. A $k$-d tree recursively divides the domain along the coordinate axes, which makes nearest-neighbour and radius searches fast. Because the grid does not change during the run, the tree is built once at the start and reused for all queries.
For each halo and timestep, the tree returns the indices of all cells within $R_{\rm acc}$, whose gas and metal masses give $Z_{\rm IGM}^{\rm acc}$. Each query costs $\mathcal{O}(\log N + m)$ operations, where $N$ is the number of cells in the grid and $m$ the number of cells returned, so the repeated sampling is cheap even for large grids.

\texttt{GRUMPY} uses $Z_{\rm IGM}^{\rm acc}$ as the metallicity of the gas accreted during each integration step, and the metals that the galaxy gains in this way are removed from the grid (Section~\ref{sec:bubbles}). These metals then affect the later star formation, metal production and winds of the galaxy, which closes the loop between a galaxy and its environment. Halos that form in pristine regions accrete gas of almost zero metallicity, while halos in enriched regions accrete more metal-rich gas. A model with a spatially uniform IGM metallicity cannot describe this dependence on the environment.

\subsection{Coupling to the \texttt{GRUMPY} Integration Pipeline}\label{sec:coupling}

The enrichment model is closely coupled to the \texttt{GRUMPY} pipeline but changes the original solver as little as possible. It is a separate module that can be switched on, modified or switched off without changing the structure of \texttt{GRUMPY} or its equations.

Because every galaxy both enriches and samples the same grid, all galaxies must be advanced together in time, so that the metals ejected during one interval are on the grid before the next interval is sampled. Whereas the original \texttt{GRUMPY} code integrates the ODEs of each galaxy independently over its full mass accretion history in a single call to the ODE solver, the coupled pipeline divides the time span between the first and the last snapshot of the halo catalogue into a common grid of $N_{\rm step}$ epochs equally spaced in cosmic time ($N_{\rm step}=50$ in this work, i.e. 49 integration intervals, the same number of epochs as the snapshots of Section~\ref{sec:gal_cat}) and, within each interval, loops over all galaxies. Halo positions at the beginning and at the end of an interval are obtained by linear interpolation between the snapshot positions. For each galaxy, the calculation then has four steps. First, the local IGM metallicity is sampled at the position of the halo at the beginning of the interval, as a mass-weighted average within its virial radius (Section~\ref{sec:sampling_igm}). The resulting $Z_{\rm IGM}^{\rm acc}$ is held fixed during the interval and is used by the \texttt{GRUMPY} solver as the metallicity of the gas accreted during that interval. Second, \texttt{GRUMPY} advances the galaxy over the interval and updates the gas mass of the halo, the stellar mass, the star formation rate and the metallicity of the galaxy with its standard prescriptions. From the star formation rate and the stellar mass, it also computes the mass of gas expelled by winds and the metal mass ejected from the interstellar medium during the interval (Section~\ref{sec:metal_ejection}), which are passed to the IGM enrichment module.

Third, the metals that came with the accreted gas are removed from the bubbles that supplied them (Section~\ref{sec:bubbles}). Fourth, the enrichment module adds the newly ejected gas and metals to the persistent bubble of the halo. If the stellar mass of the halo has changed, the wind radius is recomputed with the momentum-driven wind model, so the bubble grows with the galaxy. The module then removes the previous bubble of the halo from the IGM grid and deposits the updated bubble at the current position of the halo with the chosen kernel. The grid therefore always shows the current distribution of metals, and the metal mass is conserved exactly.

The galaxies processed next sample the updated grid, and so do all galaxies at the beginning of the following interval. The metals ejected by a galaxy during one interval thus enter the accretion metallicity of its neighbours in the next one, and so affect their cooling, star formation and metal production.

The IGM grid persists through the whole run and collects the metals of all halos in the simulation. Because all halos share it, the bubbles of different galaxies can overlap, and the model includes the pre-enrichment of dense regions by neighbouring galaxies. The fixed geometry of the grid also makes the spatial searches efficient, since the $k$-d tree of cell centres is built only once. The metal field itself is rebuilt at every time interval. As described in Section~\ref{sec:bubbles}, the bubble of each halo is removed from the grid and deposited again at the current halo position with the current wind radius, so all bubbles are refreshed once per interval. The cost of an interval is set by the number of cells covered by the bubbles and by the associated $k$-d tree searches, and is the same as that of summing all bubbles from scratch. We remove and re-deposit each bubble separately because this lets each bubble move and grow independently while it is represented exactly once on the grid. Before the final grid is written to disk, we sum the stored bubble contributions again to remove the floating-point round-off errors accumulated by the incremental updates, which lie many orders of magnitude below any metallicity considered in this work.

For comparison, the whole enrichment module can be switched off. No metal bubbles are then created or updated, nothing is deposited on the grid, and the IGM metallicity used by \texttt{GRUMPY} is a constant, spatially uniform value set in the configuration file. In this mode, the pipeline reduces exactly to the original \texttt{GRUMPY} model. Comparing runs with and without the module, which are otherwise identical, isolates the effect of the patchy IGM metallicity on the galaxies.

\section{Results}\label{sec:results}
\subsection{Properties of the Enriched IGM}\label{sec:enriched_igm}

\begin{figure*}
    \centering \includegraphics[width=\textwidth]{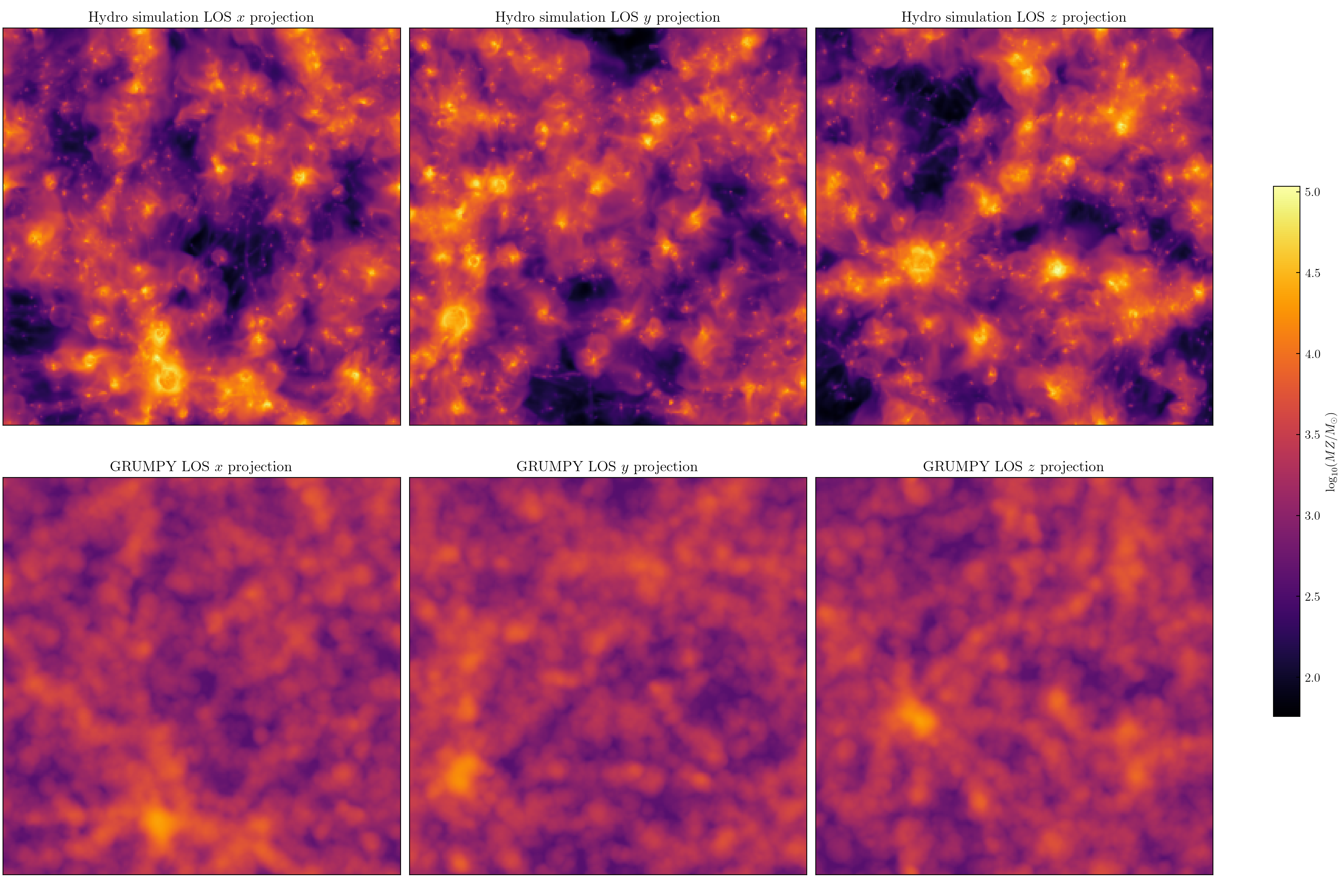}
    \caption{Line-of-sight projections of the IGM metal mass at $z=0$, computed as $Z \times M_{\rm gas}$ per cell and averaged along the $x$, $y$ and $z$ directions (left to right). \emph{Top}: hydrodynamical simulation, where $M_{\rm gas}$ is the gas mass of each hydrodynamic cell. \emph{Bottom}: \texttt{RAMSES} DMO + \texttt{GRUMPY} pipeline, where $M_{\rm gas}$ and $M_Z$ are stored directly on the $256^3$ Eulerian IGM grid. Both runs share the same initial conditions. Enriched filaments and nodes, and underdense voids, appear at the same places in both, so our simplified DMO + semi-analytical approach reproduces the large-scale distribution of metals at a fraction of the computational cost.}
    \label{fig:camels_grumpy_stack}
\end{figure*}

We begin with a visual comparison between the metal distribution of our pipeline and that of a full hydrodynamical simulation started from the same initial conditions as our DMO simulation (Section~\ref{sec:ramses}), which we call the hydrodynamical simulation. For both simulations, we average the metal mass per cell along each line of sight. For the hydrodynamical simulation, the metal mass of a cell is $M_{Z,i}^{\rm hydro} = Z_i^{\rm hydro}\,M_{{\rm gas},i}^{\rm hydro}$, where $Z_i^{\rm hydro}$ and $M_{{\rm gas},i}^{\rm hydro}$ are the metallicity and gas mass of each hydrodynamic cell. For \texttt{GRUMPY}, the IGM grid of our model stores $M_{{\rm gas},i}$ and $M_{Z,i}$ directly in each cell. As shown in Figure~\ref{fig:camels_grumpy_stack}, the \texttt{GRUMPY} projection closely reproduces the large-scale distribution of metals in the hydrodynamical simulation. Enriched filaments and nodes appear at the same places, and underdense voids remain metal-poor in both. The contrast between enriched and pristine regions is weaker in \texttt{GRUMPY}, because the metals of each galaxy are spread evenly over a large bubble.

The two differ in two regimes. The first is at the low-metallicity end and comes from the different mass resolutions of the two simulations. The \texttt{RAMSES} DMO run resolves halos down to $\sim10^{10}\,M_\odot$, whereas the hydrodynamical simulation has an effective halo mass resolution of $\sim10^{11}\,M_\odot$. The two runs have nearly the same particle mass, but a dark matter halo needs only about 100 particles to be a bound object and for the halo mass function to be complete, while a halo of the hydrodynamical simulation needs about 1000 particles to resolve the cooling of its gas and its star formation. The faint, low-mass galaxies that produce the low-$Z$ tail in \texttt{GRUMPY} are therefore absent from the hydrodynamical simulation, which does not capture the low-$Z$ end of the $Z_{\rm IGM}$ distribution well. The second is at the high-metallicity end, where the hydrodynamical simulation has metal-rich circumgalactic gas that \texttt{GRUMPY} lacks, because our grid does not resolve it, and possibly also because \texttt{GRUMPY} has no AGN feedback.

\begin{figure}
    \centering \includegraphics[width=0.95\columnwidth]{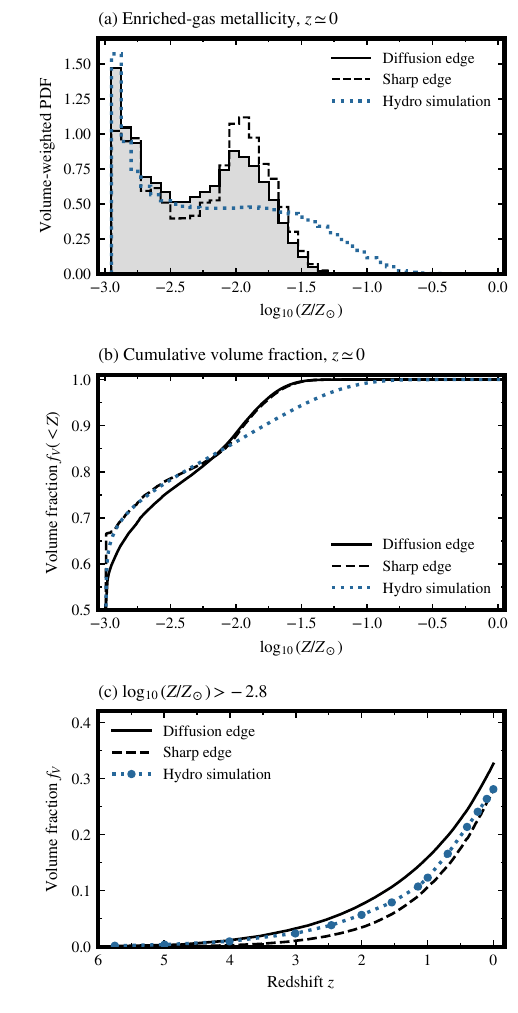}
\caption{
\emph{Top}: Volume-weighted PDF of the gas metallicity at $z\simeq0$ in the \texttt{GRUMPY} diffusion-edge run (solid line and grey fill), the sharp-edge run (dashed line) and the hydrodynamical simulation (dotted line). Each PDF is normalized to unit area over $\log(Z/Z_\odot)>-2.95$, which excludes the unenriched gas at the floor. \texttt{GRUMPY} cells all have the same volume; the cells of the hydrodynamical simulation are weighted by their volume.
\emph{Middle}: Fraction of the volume with metallicity below $Z$, $f_V(<Z)$.
\emph{Bottom}: Volume fraction above $\log(Z/Z_\odot)=-2.8$ as a function of redshift. At $z=0$, the sharp-edge run agrees with the hydrodynamical simulation by construction, because we tune $K$ to this value.}
    \label{fig:Z_distribution_evolution}
\end{figure}

Figure~\ref{fig:Z_distribution_evolution} makes this comparison quantitative with the probability density function (PDF) of the metallicity in \texttt{GRUMPY} and in the hydrodynamical simulation. The \texttt{GRUMPY} runs shown here use a metallicity floor of $\log(Z/Z_\odot)=-3$ on the IGM grid, motivated by Population~III pre-enrichment, as in the original \texttt{GRUMPY} paper \citep{Kravtsov.Manwadkar.2022}. We remove this floor in later sections, which lets us follow the low-$Z$ tail of the distribution.

The two \texttt{GRUMPY} runs differ only in the deposition kernel (Section~\ref{sec:eulerian_igm}). The sharp-edge kernel spreads the metals of a galaxy uniformly inside $R_{\rm wind}$, so each bubble has a single metallicity, and no gas lies between the floor and the metallicity of the most dilute bubble. The diffusion-edge kernel replaces the sharp boundary with a smooth fall-off of width $D=50$\,kpc, which stands for the mixing of metals across the bubble surface. Part of the metals then sit in a weakly enriched shell around each bubble, so the same metals fill more volume at lower metallicity. The diffusion-edge run therefore has less gas at the floor than the sharp-edge run, and more gas just above it (top and middle panels).

The top panel of Figure~\ref{fig:Z_distribution_evolution} shows the distribution of gas metallicity across all IGM grid cells at $z=0$, with the distribution of the hydrodynamical simulation overlaid for comparison. The \texttt{GRUMPY} metallicity distribution is broad and strongly non-Gaussian, spanning nearly two orders of magnitude in $Z/Z_\odot$. It has a broad component at low metallicity and a narrow peak at $\log(Z/Z_\odot)\approx-2$. The broad component comes from the large and dilute bubbles of the most massive galaxies, and the narrow peak from galaxies over a wide range of masses whose bubbles reach nearly the same metallicity. We explain this shape with a Monte Carlo model in Section~\ref{sec:analytical_stats}.

In both \texttt{GRUMPY} runs and in the hydrodynamical simulation, much of the enriched volume lies just above the floor, and the median metallicities of the enriched gas are similar, so the semi-analytical approach reproduces the bulk of the large-scale enrichment of the IGM. The volumes above $\log(Z/Z_\odot)=-2$ are similar as well, 13.5 per cent in the hydrodynamical simulation and about 12 per cent in both \texttt{GRUMPY} runs. However, the hydrodynamical simulation has a tail of more metal-rich gas extending to near-solar values that is absent in \texttt{GRUMPY}. Part of this gas is circumgalactic. In the hydrodynamical simulation, the metallicity rises towards the halo centres and reaches $\log(Z/Z_\odot)\approx-1$ near halos above $10^{12}\,M_\odot$ (Appendix~\ref{sec:appendix_cgm_radial}), while our grid, with cells of 146 comoving kpc, does not resolve the gas around halos. Our bubbles are also well mixed, so a single bubble cannot exceed $\log(Z/Z_\odot)\approx-2.0$, and overlapping bubbles reach about $-1.5$ (Section~\ref{sec:analytical_stats}). Finally, \texttt{GRUMPY} has no AGN feedback, so in our model the galaxies in halos above $10^{12}\,M_\odot$ no longer eject metals, while in the hydrodynamical simulation AGN-driven outflows can carry their metals into the surrounding gas. The missing AGN outflows are therefore another possible cause of the missing metal-rich gas.

A more intuitive measure of enrichment is the fraction of the volume above a given metallicity. The middle panel of Figure~\ref{fig:Z_distribution_evolution} shows its complement, the fraction of the volume below a threshold $Z_{\rm th}$, $f_V(<Z_{\rm th})$. For the hydrodynamical simulation we use the volumes of the AMR leaf cells. The curves start at the floor, where the unenriched gas fills 67 per cent of the volume in the sharp-edge run, 50 per cent in the diffusion-edge run and 57 per cent in the hydrodynamical simulation. They reach unity at $\log(Z/Z_\odot)\approx-1.5$ in both \texttt{GRUMPY} runs, while the hydrodynamical simulation still has 0.7 per cent of its volume above $\log(Z/Z_\odot)=-1$. Metal-rich gas therefore fills only a small fraction of the volume in all three. Above $\log(Z/Z_\odot)=-2.8$, the threshold used below, the enriched fraction is 32.6 per cent in the diffusion-edge run and 28.1 per cent in both the sharp-edge run and the hydrodynamical simulation. The last two agree by construction, because we chose $K$ to match this value (Section~\ref{subsec:wind_radius}). This choice fixes only this one number, not the shape of the distribution or the growth of the enriched volume. Other values of $K$ change the enriched volume and shift the narrow peak, but the peak itself and the lack of metal-rich gas remain (Appendix~\ref{sec:appendix_wind_K}).

The bottom panel of Figure~\ref{fig:Z_distribution_evolution} shows how the volume enriched above $\log(Z/Z_\odot)=-2.8$ grows with time. At early times, enriched regions fill only a small part of the IGM, because the galaxies are less massive and have had little time to eject and spread their metals. Later, continued star formation and halo growth increase both the mass of metals and the wind radii, so the bubbles grow and overlap. The enriched volume therefore increases steadily towards low redshift, as the metals spread gradually through the cosmic web.

Because we tune $K$ at $z=0$ only, the growth at earlier times is a test of the model. Up to $z\approx4$, the enriched volume of the hydrodynamical simulation lies between those of our two runs. At $z=2$, the enriched volume of the sharp-edge run is 61 per cent of that of the hydrodynamical simulation, and that of the diffusion-edge run is 133 per cent. The sharp-edge run is late because the galaxies of \texttt{GRUMPY} form their stars later than those of the hydrodynamical simulation. At $z\approx2$, they have only half of its stellar mass, while at $z=0$ they have about 1.4 times as much. Because we follow only halos that reach $10^{10}\,M_\odot$ (Section~\ref{sec:MAH}), we miss the stars formed in smaller progenitors, which may contribute to this early deficit. As long as the bubbles hardly overlap, the enriched volume grows roughly as $M_\star^{3/4}$ (Equation~\eqref{eq:Rwind_Mstar}), so the lack of stars at high redshift is large enough to explain the delay. In the diffusion-edge run, the weakly enriched shells around the bubbles make the enriched volume larger than in the hydrodynamical simulation.

\subsection{Halo Ambient Metallicity and Environmental Pre-enrichment}\label{sec:ambient}

\begin{figure*}
    \centering \includegraphics[width=\textwidth]{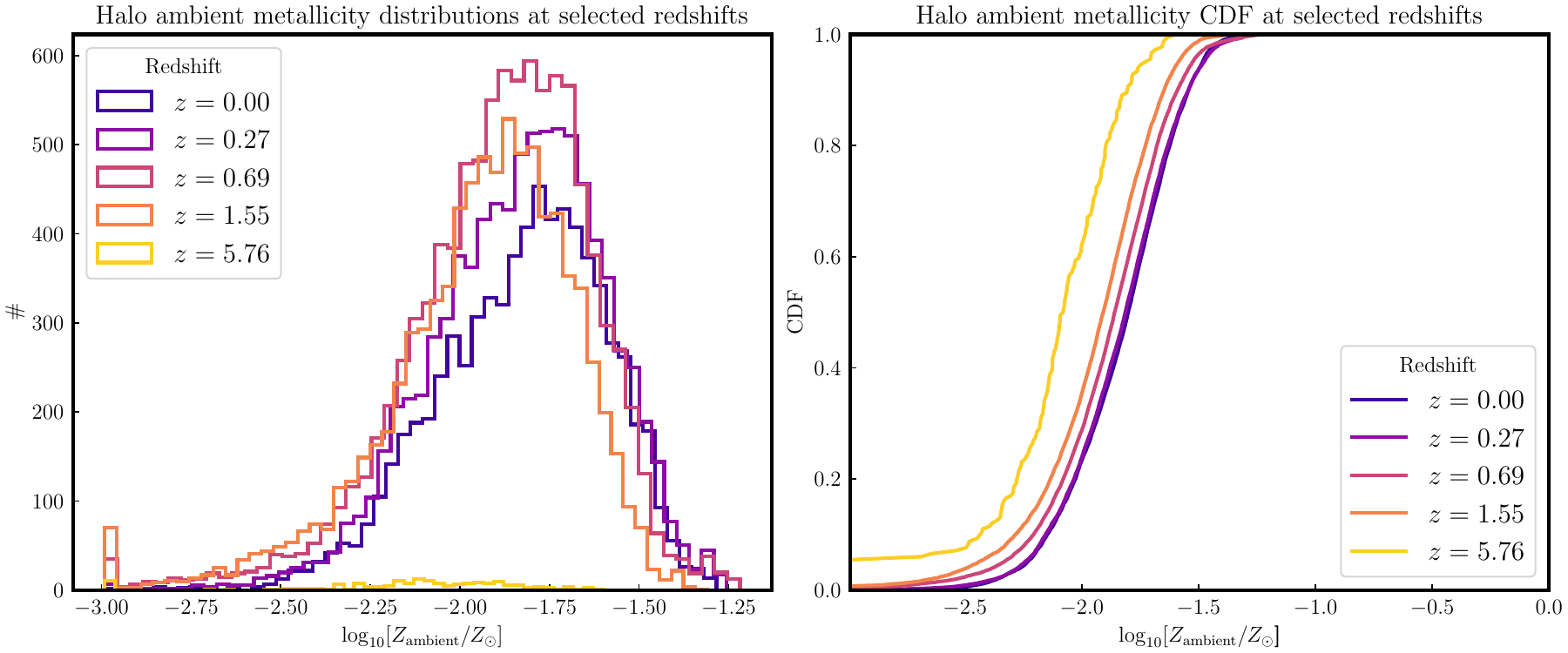}
    \caption{
Both panels show the diffusion-edge run. \emph{Left}: Distribution of halo ambient metallicity $Z_{\rm ambient}$ at selected redshifts, defined as the gas-mass-weighted metallicity averaged within the halo virial radius $r_{200}$ for each galaxy in the \texttt{RAMSES} DMO + \texttt{GRUMPY} pipeline. Halos at the metallicity floor form the spike at $\log(Z_{\rm ambient}/Z_\odot)\approx-3$.
\emph{Right}: Cumulative distribution functions of $Z_{\rm ambient}$ at the same redshifts. After $z\approx1.5$, the galaxy population moves to higher ambient metallicities.
}

    \label{fig:ambientZ_distribution_evolution}
\end{figure*}

With a spatially resolved IGM metallicity, we can measure the metallicity of the gas around each galaxy before it is accreted. We call it the \emph{halo ambient metallicity}, $Z_{\rm ambient}$. It is the accretion metallicity $Z_{\rm IGM}^{\rm acc}$ of Equation~\eqref{eq:ZIGM_acc}, i.e. the gas-mass-weighted metallicity within the halo virial radius $r_{200}$ (Section~\ref{sec:sampling_igm}).

The left panel of Figure~\ref{fig:ambientZ_distribution_evolution} shows the distribution of halo ambient metallicities at several redshifts. The typical halo sits in gas with $\sim$1 per cent of the solar metallicity at every redshift, because each galaxy is surrounded by its own wind bubble as soon as it starts to eject metals. At $z\gtrsim2$, most metals around a typical galaxy come from its own bubble, while at $z=0$ the bubbles of its neighbours contribute about two thirds of them. A few halos, mostly at high redshift, have no metals around them and form the spike at the floor. After $z\approx1.5$, the distribution loses its low-metallicity tail and moves slowly to higher metallicities.

The right panel of Figure~\ref{fig:ambientZ_distribution_evolution} shows the cumulative distribution function (CDF) of $Z_{\rm ambient}$ at the same redshifts. The CDF becomes steeper at low redshift, so the ambient metallicities become more similar as the bubbles grow and overlap.

Pre-enrichment is therefore concentrated around galaxies, while at least half of the volume is still unenriched at $z=0$ (Figure~\ref{fig:Z_distribution_evolution}). Because $Z_{\rm ambient}$ is also the metallicity of the gas that a galaxy accretes, the galaxies in our model accrete gas whose metallicity depends on time and on their environment, which a uniform metallicity floor cannot describe.

\subsection{Impact of the Patchy IGM Metallicity on Galaxy Properties}\label{sec:zigm_impact}

\begin{figure}
    \centering \includegraphics[width=\columnwidth]{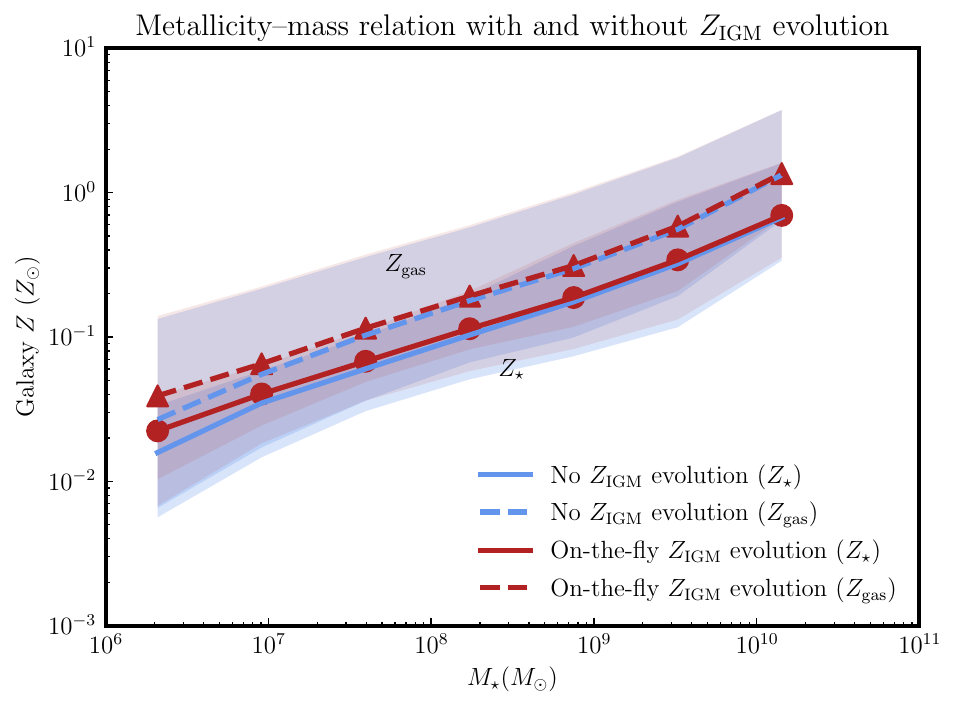}
\caption{
Stellar and gas-phase mass--metallicity relations comparing models with a fixed IGM metallicity and with our patchy metal enrichment model. Solid lines show the median stellar metallicity $Z_\star$, while dashed lines show the median gas-phase metallicity $Z_{\rm gas}$ as a function of stellar mass. Blue curves correspond to the model with a fixed IGM metallicity, and red curves to the patchy metal enrichment model. Shaded regions indicate the $2\sigma$ scatter at fixed stellar mass.
}

    \label{fig:Z_M_ZIGM_evol}
\end{figure}

\begin{figure*}
    \centering \includegraphics[width=\textwidth]{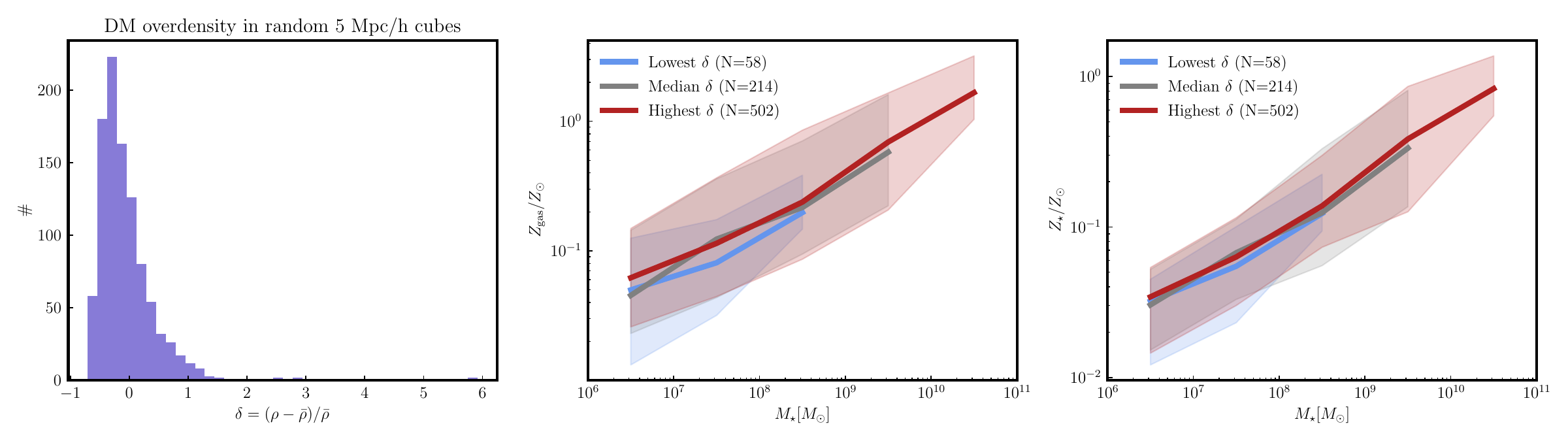}
\caption{
\emph{Left}: Distribution of dark matter overdensity $\delta=(\rho-\bar{\rho})/\bar{\rho}$ measured in randomly placed $5\,{\rm Mpc}/h$ cubes within the simulation volume.
\emph{Middle}: Gas-phase mass--metallicity relation ($Z_{\rm gas}=M_{Z,{\rm gas}}/M_{\rm gas}$) for galaxies residing in low-, intermediate-, and high-overdensity environments, as defined by the smoothed dark matter field.
\emph{Right}: Stellar mass--metallicity relation for the same environment bins. The metallicities of galaxies depend only weakly on the large-scale environment. Lines show the medians in bins of 1 dex in $M_\star$, and shaded regions contain the central 95 per cent of the galaxies.
}

    \label{fig:Z_M_env}
\end{figure*}

One motivation for evolving $Z_{\rm IGM}$ on the fly is to test whether pre-enrichment by the environment measurably changes the chemical evolution of dwarf galaxies, compared with the usual uniform and constant IGM metallicity floor. In the \texttt{GRUMPY} regulator model, the metallicity of the accreted gas enters the chemical evolution of the gas through the inflow term, with the accretion metallicity of Equation~\eqref{eq:ZIGM_acc}, so it can change the gas metallicity $Z_{\rm gas}$ and, indirectly, the stellar metallicity $Z_\star$. Figures~\ref{fig:Z_M_ZIGM_evol} and \ref{fig:Z_M_env} show the size of this effect in our \texttt{RAMSES} DMO + \texttt{GRUMPY} runs.

Figure~\ref{fig:Z_M_ZIGM_evol} compares the stellar and gas-phase mass--metallicity relations computed using (i) a fixed IGM metallicity floor (``No $Z_{\rm IGM}$ evolution'') and (ii) our patchy metal enrichment model, with a spatially and temporally varying $Z_{\rm IGM}$ (``On-the-fly $Z_{\rm IGM}$ evolution''). The plot shows the median stellar metallicity $Z_\star$ and gas metallicity $Z_{\rm gas}(=M_{Z,{\rm gas}}/M_{\rm gas})$ as a function of stellar mass $M_\star$. The shaded regions indicate the $2\sigma$ scatter at fixed stellar mass.

With patchy metal enrichment, galaxies become systematically more metal-rich, and the effect grows towards low stellar mass. Both runs follow the same halos, so we can compare each galaxy with itself. Almost every galaxy is slightly more metal-rich with patchy enrichment, while its stellar mass barely changes. The increase is largest for the smallest galaxies and becomes negligible for the most massive ones. It is small compared with the scatter at fixed stellar mass, which is why the shaded regions overlap, but it is systematic.

The mass dependence follows from how the metallicity of the accreted gas compares with that of the galaxy. At $z=0$ the smallest galaxies ($M_\star=10^6$--$10^7\,M_\odot$) accrete gas with a median $\log(Z_{\rm ambient}/Z_\odot)=-1.9$, typically a factor of four below their own gas metallicity, so the accreted metals add noticeably to their metal budget. Above $10^{10}\,M_\odot$ the accreted gas is typically 1.9 dex more metal-poor than the galaxy and adds almost nothing. At a given stellar mass, the most metal-poor galaxies gain the most, so the median relation in Figure~\ref{fig:Z_M_ZIGM_evol} rises by about 45 per cent in the lowest mass bin, more than a typical galaxy does. Part of this increase is the re-accretion of metals that the galaxy ejected earlier, because each galaxy sits inside its own wind bubble (Section~\ref{sec:ambient}). This agrees with a picture in which galaxies are enriched mainly by their own metal production and recycling, and the metals brought in by inflows are a small correction \citep{Wheeler.etal.2025}.

The growth of the effect towards low stellar mass raises the question of whether the patchy IGM shapes the ultra-faint dwarfs (UFDs, $M_\star\lesssim10^5\,M_\odot$), whose stellar metallicities appear to level off near $[{\rm Fe/H}]\approx-2.5$. The MEGATRON simulations reproduce this plateau and trace it mostly to the enrichment of each progenitor halo by a single Population~III pair-instability supernova, while the few dwarfs enriched only by their neighbours lie below it \citep{Rey.etal.2026}. \citet{Wheeler.etal.2025} likewise find that the IGM accreted by UFD progenitors is too metal-poor to set their metallicities. Both results agree with our finding that internal enrichment dominates. A patchy IGM may still add scatter among UFDs, but testing this requires resolving their progenitors at high redshift, which is beyond the reach of our simulation.

The patchy IGM changes the median mass--metallicity relations only modestly, but it could still create trends with the environment. Figure~\ref{fig:Z_M_env} tests this by comparing the metallicities of galaxies in three large-scale environments defined from the dark matter distribution. The left panel shows the distribution of dark matter overdensity $\delta$ measured in randomly placed cubes of side length $5\,{\rm Mpc}/h$, where we define overdensity in the standard way,
\begin{equation}
\delta \;\equiv\; \frac{\rho-\bar{\rho}}{\bar{\rho}},
\end{equation}
with $\rho$ the dark matter density smoothed on $5\,{\rm Mpc}/h$ scales and $\bar{\rho}$ the box-averaged mean. Using this smoothed overdensity field, we classify environments into three bins corresponding to the lowest-, intermediate-, and highest-overdensity regions (with sample sizes $N$ as indicated in the legend).

The middle and right panels show the gas-phase and stellar mass--metallicity relations in these three bins. Denser regions host more galaxies, whose bubbles overlap more often, so one might expect a higher $Z_{\rm ambient}$ and more metal-rich accreted gas there. The relations, however, depend only weakly on the environment. The medians of the three bins agree within the scatter, and the small offsets at fixed $M_\star$ are much smaller than the variation from galaxy to galaxy.

The reason is the same as for the whole sample. A large part of the metals that a typical galaxy accretes from the IGM comes from its own wind bubble (Section~\ref{sec:ambient}), which depends on the galaxy and not on its large-scale environment, and even for the smallest galaxies the ambient metallicity is typically a factor of four below their gas metallicity. The chemical evolution of these galaxies is therefore set mainly by their own star formation, metal production and outflows, and the IGM metallicity is only a small correction. A stronger environmental imprint could arise where the IGM is much more enriched, for example in groups and clusters, and we leave this case to future work.

\subsection{Sensitivity of Metal Output to Wind Parameters}\label{sec:wind_sensitivity}

\begin{figure*}
    \centering \includegraphics[width=0.95\textwidth]{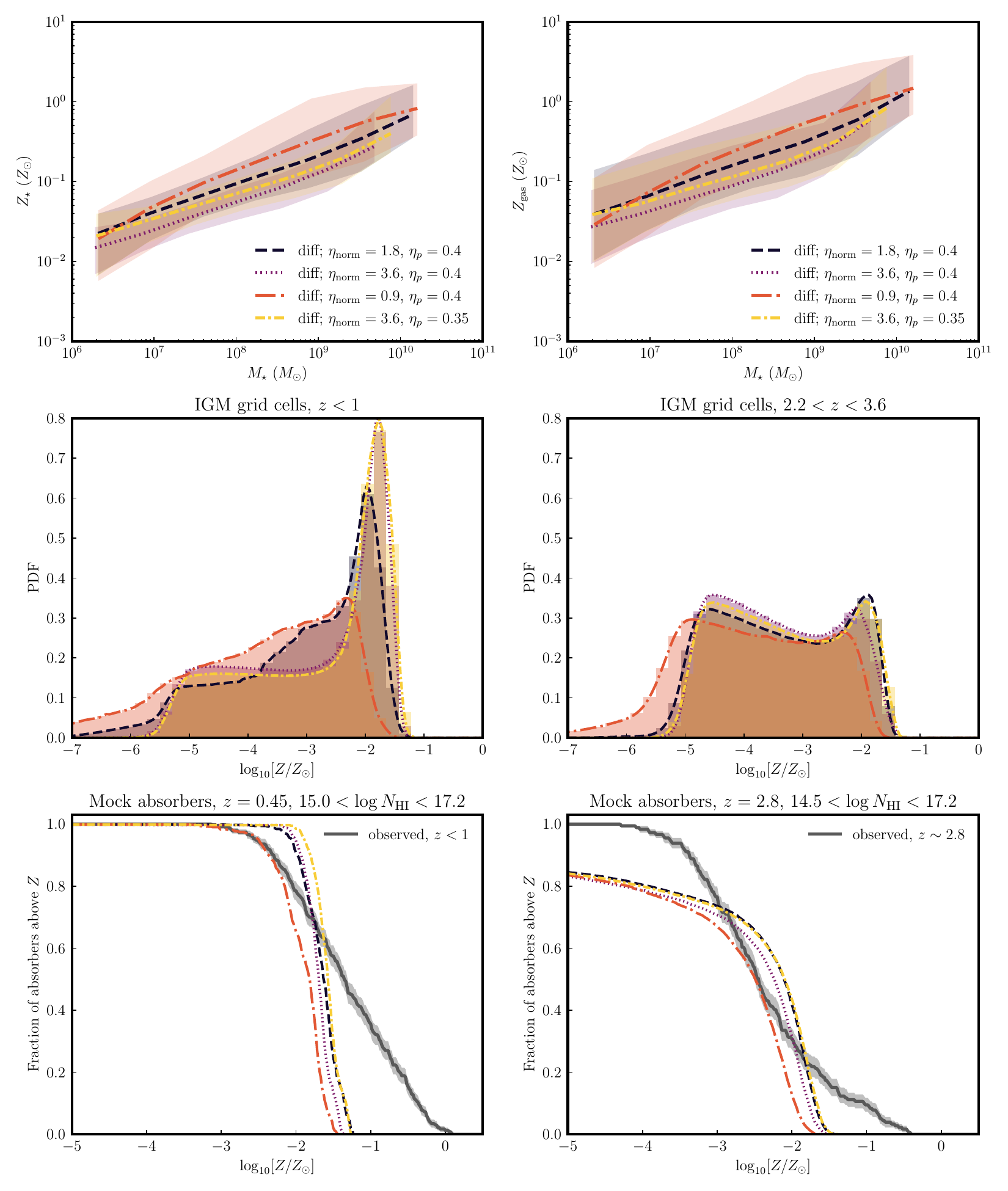}
\caption{
\emph{Top}: Stellar (left) and gas-phase (right) mass--metallicity relations for four wind models with different mass-loading normalizations $\eta_{\rm norm}$ and mass scalings $\eta_p$. Shaded regions indicate the $2\sigma$ scatter at fixed stellar mass.
\emph{Middle}: Metallicity probability density functions of IGM gas in all snapshots at $z<1$ (left) and $2.2<z<3.6$ (right) for the same wind models (histograms and kernel density estimates). These runs have no physical metallicity floor, only a numerical floor of $\log(Z/Z_\odot)=-40$ that prevents floating-point underflow, so the distributions extend to very low $Z$, in the diffuse, unenriched IGM far from any galaxy.
\emph{Bottom}: Fraction of absorbers with metallicities above $Z$, for the column densities given above each panel. Coloured lines show the mock absorbers on 10{,}000 random sightlines at $z=0.45$ (left) and $z=2.8$ (right), weighted to the observed distribution of $N_{\rm HI}$. Grey lines show the absorbers of \citet{Deepak.etal.2025}, and the bands show their 68 per cent uncertainty. The line-of-sight pipeline is described in Section~\ref{sec:mock_los}.}

    \label{fig:Z_M_dist_eta}
\end{figure*}

Pre-enrichment by the environment changes the median metallicities of our dwarf galaxies only modestly. We now ask whether the uncertain efficiency of feedback changes them more. In Figure~\ref{fig:Z_M_dist_eta}, we vary the wind parameters and show both the metallicity relations of the galaxies and the metallicity PDFs of the IGM.

In \texttt{GRUMPY}, feedback and enrichment are directly connected. The outflow rate is $\eta_{\rm wind}\,\mathrm{SFR}$ (Equation~\eqref{eq:mdot_out}), with the mass-loading factor of Equation~\eqref{eq:eta_wind}, whose exponent we write as $\eta_{\rm power}=-\eta_p$. The parameter $\eta_{\rm norm}$ sets the overall amplitude of the mass loading, and $\eta_p$ sets how strongly it varies with stellar mass. A larger $\eta_{\rm norm}$ drives more gas and metals out of the ISM at fixed galaxy properties and lowers the stellar and gas metallicities. Changing $\eta_p$ moves this effect between low- and high-mass galaxies, and so changes which part of the mass--metallicity relation is lowered most.

The four curves in Figure~\ref{fig:Z_M_dist_eta} correspond to four diffusion-edge runs: (i) canonical $\eta_{\rm norm}=1.8,\ \eta_p=0.4$; (ii) weaker winds $\eta_{\rm norm}=0.9,\ \eta_p=0.4$; (iii) stronger winds $\eta_{\rm norm}=3.6,\ \eta_p=0.4$; and (iv) strong winds with altered slope $\eta_{\rm norm}=3.6,\ \eta_p=0.35$. Relative to the canonical run, the high-$\eta_{\rm norm}$ models shift both $Z_\star(M_\star)$ and $Z_{\rm gas}(M_\star)$ downward, because a larger fraction of newly produced metals is ejected before being locked into stars or recycled into the cold ISM. The low-$\eta_{\rm norm}$ model does the opposite. It keeps more metals in the galaxies and gives higher mass--metallicity relations, except for the smallest galaxies.

The middle panels show the opposite order. The wind models that lower the metallicities of galaxies put more metals into the IGM and move the metallicity PDFs to higher values at $z<1$, while weaker winds enrich the IGM less at both epochs. These opposite trends in the top and middle panels come from the ejection of metals. The metals that a galaxy does not keep go into the surrounding IGM, so stronger outflows both remove metals from the ISM and enrich the environment. Since these runs have no physical metallicity floor (Section~\ref{sec:Zgrid}), the PDFs extend to very low $Z$, in the diffuse IGM far from any galaxy. Changing $\eta_p$ mainly changes the shape of these trends, because it changes how much low- and high-mass galaxies contribute to the metal budget. None of the four models, however, reproduces the most metal-rich absorbers of the \citet{Deepak.etal.2025} compilation (bottom panels).

The most metal-rich absorbers probably arise where the sightline intersects the inner CGM of a halo, a phase our model does not include. The observed absorbers are selected by their H\,{\sc i} absorption, without regard to nearby galaxies, so the samples include such circumgalactic gas. The mismatch at high $Z$ therefore probably reflects the structure of the CGM, which our well-mixed bubbles do not describe, and possibly the missing AGN feedback (Section~\ref{sec:enriched_igm}), at least as much as the calibration of the winds.

The bottom panels of Figure~\ref{fig:Z_M_dist_eta} compare mock absorbers with the observed compilation of \citet{Deepak.etal.2025}. They show the fraction of absorbers above a given metallicity at $z=0.45$ (left) and $z=2.8$ (right) for the same four wind models. The mock absorbers are selected in the same way as the observed ones. Their metallicities are taken from the $Z_{\rm IGM}$ grid, so they depend on the wind parameters in a similar way to the middle panels, although at both epochs the model with $\eta_{\rm norm}=3.6$ and $\eta_p=0.4$ gives slightly less enriched absorbers than the canonical one. At $z=0.45$, all four models enrich the mock absorbers at least as often as observed, but none of them reproduces the full range of the observed metallicities. At this redshift, the model with weaker winds stays closest to the observed distribution at low metallicities, but it has almost no absorbers above $\log(Z/Z_\odot)=-1.5$. The other models have at least as many absorbers above $-2$ as observed, but still too few above $-1.5$. At $z=2.8$, about 16 per cent of the mock absorbers lie below $\log(Z/Z_\odot)=-5$, while all the observed ones lie above this value. However, the comparison at low metallicity is limited by the upper limits, which make up most of the observed values there and which we count as measurements (Section~\ref{sec:mock_los}). Section~\ref{sec:mock_los} describes how we build these mock absorbers from random lines of sight through the simulation volume, including the smoothing of the baryons and the estimate of the column densities.

\subsection{Mock Absorbers and Comparison with Observed Lyman-$\alpha$ Absorbers}\label{sec:mock_los}

\begin{figure*}
    \centering \includegraphics[width=\textwidth]{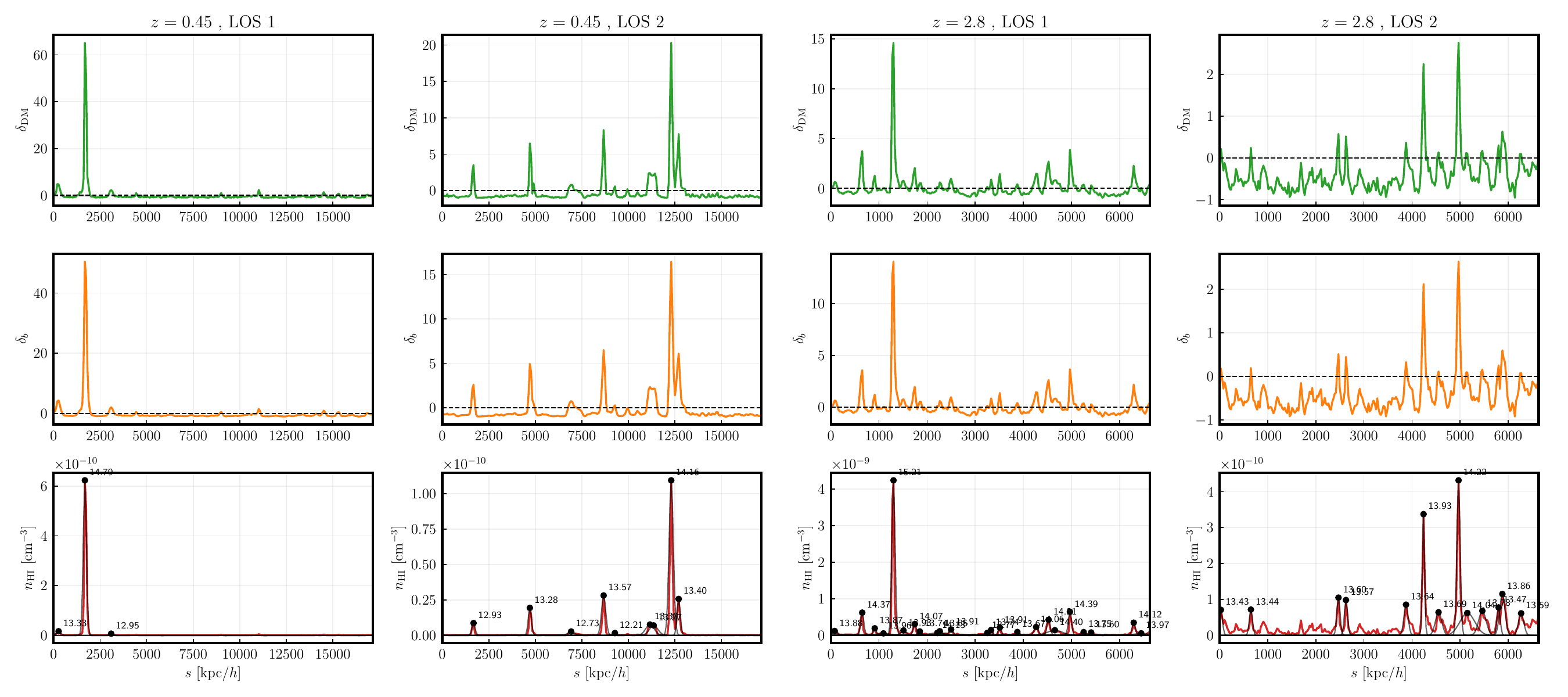}
\caption{
Mock absorber construction along representative lines of sight (LOS). We show four LOS in total: two at $z=0.45$ and two at $z=2.8$. For each LOS, the top row shows the raw dark-matter overdensity $\delta_{\rm DM}$, the middle row shows the Jeans-smoothed baryon overdensity proxy $\delta_b$, and the bottom row shows the corresponding $n_{\rm HI}(s)$ profile. Absorber candidates are identified as peaks in $n_{\rm HI}$; black points mark accepted peaks, and black Gaussian curves show the peak-by-peak profile approximation used to infer column densities. Labels next to peaks give $\log(N_{\rm HI}/{\rm cm}^{-2})$ estimated from the fitted width.
}

    \label{fig:LOS}
\end{figure*}

\begin{figure*}
    \centering \includegraphics[width=\textwidth]{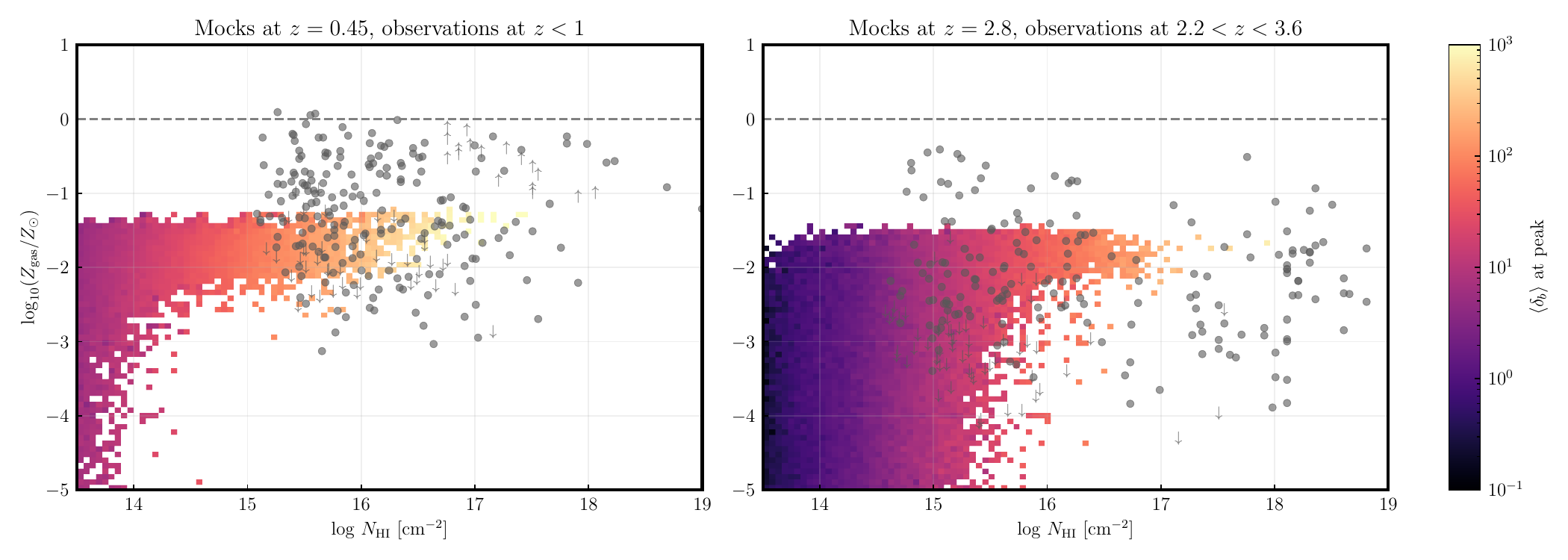}
\caption{
Mock absorber metallicity--column-density relation compared with observations at two epochs. Left: mocks at $z=0.45$ and observations at $z<1$. Right: mocks at $z=2.8$ and observations at $2.2<z<3.6$. Coloured bins show the mock absorbers from 10{,}000 random sightlines per epoch, built with the pipeline of Figure~\ref{fig:LOS}, in the plane of $\log(N_{\rm HI}/{\rm cm^{-2}})$ and $\log(Z_{\rm gas}/Z_\odot)$. The colour of each bin is the mean baryon overdensity $\langle\delta_b\rangle$ of its absorbers at the absorber peak, on a logarithmic scale from 0.1 to $10^3$. Grey circles show the metallicities measured for the absorbers of \citet{Deepak.etal.2025}, and grey arrows show upper and lower limits. No metallicity floor is imposed on the IGM grid, so mock absorbers in low-density regions can reach arbitrarily low metallicities, and those without metals lie below the plotted range. The mock absorbers stay below $\log(Z/Z_\odot)\approx-1.2$, while many of the observed ones are more metal-rich.}

    \label{fig:Z_NHI_obs_overlay}
\end{figure*}

We now compare the model more directly with observations, using mock absorbers and observed samples of Lyman-$\alpha$ absorbers. We build the mock absorbers of Figures~\ref{fig:LOS} and \ref{fig:Z_NHI_obs_overlay} with the Fluctuating Gunn--Peterson Approximation \citep[FGPA;][]{Weinberg.etal.1997, Croft.etal.1998} method of \citet{Sorini.etal.2016}.

For each target snapshot, we load (i) the \texttt{RAMSES} DMO particle data and (ii) the corresponding $Z_{\rm IGM}$ grid. We first deposit dark-matter particles on a Cartesian mesh with cloud-in-cell (CIC) assignment to obtain $\rho_{\rm DM}$ and define
\begin{equation}
\delta_{\rm DM} \equiv \frac{\rho_{\rm DM}}{\langle \rho_{\rm DM}\rangle} - 1.
\end{equation}
To emulate baryon-pressure filtering in collisionless simulations, we smooth the overdensity field with a Gaussian kernel in Fourier space,
\begin{equation}
\delta_b(\mathbf{k}) = \delta_{\rm DM}(\mathbf{k})\exp\!\left(-\lambda_G^2 k^2\right),
\end{equation}
\noindent where $\lambda_G$ is the effective smoothing scale (implemented in practice as periodic 1D smoothing along each LOS after sampling).
We set the full width at half maximum of this Gaussian equal to the comoving Jeans length, $\lambda_J=c_s\,[a/(4\pi G\bar{\rho}_{m,0})]^{1/2}$, where $c_s$ is the isothermal sound speed and $\bar{\rho}_{m,0}$ the mean matter density today, so that $\lambda_G=\lambda_J/(4\sqrt{\ln 2})\approx0.3\,\lambda_J$. For a temperature of $1.09\times10^4\,{\rm K}$ and $\mu=0.59$, $\lambda_J\approx230\,{\rm kpc}$ at $z=0.45$ and $140\,{\rm kpc}$ at $z\approx2.8$.

We then adopt the FGPA temperature--density closure,
\begin{equation}
T = T_0(1+\delta_b)^{\gamma-1},
\end{equation}
and compute the neutral hydrogen density along each LOS as
\begin{equation}
\begin{aligned}
n_{\rm HI}(s) &=
A_{\rm FGPA}
\left(\frac{8.28\times10^{-13}\ {\rm s}^{-1}}{\Gamma_{\rm HI}}\right)
\left(\frac{\Omega_b h^2}{0.0227}\right)^{2}
\left(\frac{1+z}{4}\right)^{6} \\
&\quad \times
\left(\frac{T_0}{1.09\times10^4\ {\rm K}}\right)^{-0.7}
\left[1+\delta_b(s)\right]^{2-0.7(\gamma-1)},
\end{aligned}
\label{eq:nhi_fgpa_mock}
\end{equation}
which holds for optically thin gas in photoionization equilibrium with a uniform ionizing background. The constant $A_{\rm FGPA}=8.7\times10^{-11}\,{\rm cm^{-3}}$ is the value of $n_{\rm HI}$ at the mean density when all the factors in round brackets are unity. We use $T_0=1.09\times10^4\,{\rm K}$ and $\gamma=1.56$ \citep{Sorini.etal.2016} at both epochs, because $n_{\rm HI}$ depends only weakly on the temperature. We take $\Omega_b h^2=0.022$ from our cosmology. For the photoionization rate $\Gamma_{\rm HI}$ we take measured values, $1.4\times10^{-13}\,{\rm s^{-1}}$ at $z=0.45$ \citep{Khaire.etal.2019} and $8.6\times10^{-13}\,{\rm s^{-1}}$ at $z=2.8$ \citep{Becker.Bolton.2013}. We do not calibrate any of these values to the mean flux of the forest, and only $\Gamma_{\rm HI}$ changes with redshift.
In real space, the optical depth is then
\begin{equation}
\tau_{\rm real}(s)\propto n_{\rm HI}(s),
\end{equation}
so peaks in $n_{\rm HI}$ are also peaks in the absorption.

For each epoch, we draw random LOS origins and directions in the periodic box, sample fields by trilinear interpolation, and identify absorber candidates as local maxima in smoothed $n_{\rm HI}(s)$ that exceed one per cent of the largest value on the sightline and have $\delta_b>0$. Around each peak, we measure the full width at half maximum (FWHM), convert to a Gaussian width,
\begin{equation}
\sigma = \frac{{\rm FWHM}}{2\sqrt{2\ln2}},
\end{equation}
and estimate column density as
\begin{equation}
N_{\rm HI}\approx n_{{\rm HI,peak}}\sqrt{2\pi}\,\sigma.
\label{eq:NHI_peak_gauss}
\end{equation}
The absorber metallicity is assigned from the same LOS segment using an $n_{\rm HI}$-weighted mean of sampled $Z_{\rm IGM}$ values,
\begin{equation}
Z_{\rm abs}=
\frac{\sum_i Z_i\,n_{{\rm HI},i}}{\sum_i n_{{\rm HI},i}},
\end{equation}
and we report $\log(Z_{\rm abs}/Z_\odot)$. Absorbers outside all wind bubbles contain no metals. We keep them, because the observed samples also contain absorbers in which no metals are detected.

We compare the mocks with the compilation of \citet{Deepak.etal.2025}, which covers $0.2\lesssim z\lesssim0.9$ and $2.2\lesssim z\lesssim3.6$, using our snapshots at $z=0.45$ and $z=2.8$. The observed absorbers were selected by their H\,{\sc i} absorption, so metal-poor absorbers are part of the samples. For many of them, however, only an upper limit on the metallicity is known. Here we count these limits as measurements, which can only make the observed samples look more metal-rich than they are. We select the mock and the observed absorbers in the same way. First, we keep only absorbers with $10^{15}<N_{\rm HI}<10^{17.2}\,{\rm cm^{-2}}$ at $z<1$ and $10^{14.5}<N_{\rm HI}<10^{17.2}\,{\rm cm^{-2}}$ at $z\sim2.8$. Second, we weight the mock absorbers so that their distribution of $N_{\rm HI}$ matches the observed one. Finally, \citet{Deepak.etal.2025} give metallicities relative to $Z_\odot=0.0154$ \citep{Asplund.etal.2021}. We convert them to our value, $Z_\odot=0.0196$, which lowers them by 0.10 dex. The comparison is still approximate, because the observed metallicities rely on photoionization models and our column densities on a density field with cells of 146 comoving kpc.

Figure~\ref{fig:LOS} shows the method on four sightlines, two at $z=0.45$ and two at $z=2.8$. For each sightline, the rows show the dark-matter overdensity $\delta_{\rm DM}$ (top), the Jeans-smoothed baryon overdensity $\delta_b$ (middle), and the resulting $n_{\rm HI}(s)$ profile with the identified absorbers and their Gaussian fits (bottom). The comparison of the top and middle rows shows the effect of the smoothing, which removes the small-scale fluctuations of the collisionless dark matter and keeps only structures larger than the Jeans length. The overdense regions that remain in $\delta_b$ produce the peaks in $n_{\rm HI}$, whose Gaussian fits give the column densities through Equation~\eqref{eq:NHI_peak_gauss}. The sightlines at $z=0.45$ generally have broader and more metal-rich peaks than those at $z=2.8$, because the galaxies and their wind bubbles keep growing towards low redshift. At high redshift, the IGM is denser on average, but the enriched regions are fewer and smaller, so the absorbers are typically less metal-rich.

Figure~\ref{fig:Z_NHI_obs_overlay} applies this method to 10{,}000 random sightlines per epoch ($z=0.45$ and $z=2.8$) and places the mock absorbers in the $\log N_{\rm HI}$--$\log(Z_{\rm abs}/Z_\odot)$ plane, together with the observed compilation of \citet{Deepak.etal.2025}. Each bin of this plane is coloured by the mean baryon overdensity $\langle\delta_b\rangle$ of its absorbers, measured at the absorber peak, on a logarithmic scale. In the mocks, the fraction of absorbers without metals falls as the column density rises. It becomes negligible above $N_{\rm HI}\sim10^{14}\,{\rm cm^{-2}}$ at $z=0.45$ and above $N_{\rm HI}\sim10^{15}\,{\rm cm^{-2}}$ at $z=2.8$. The reason is that strong absorbers arise in dense gas close to halos, and this gas lies inside a wind bubble more often than the diffuse gas far from galaxies, which produces the weak absorbers. Our bubbles are well mixed, so the dense and the diffuse gas in a bubble have about the same metallicity. As a result, once the absorbers contain metals, their metallicity rises only slowly with column density. The observed absorbers do not become more metal-rich with column density either.

At a given column density, the mock absorbers at $z=0.45$ are more metal-rich than those at $z=2.8$, as expected from the steady growth of the enriched volume (Figure~\ref{fig:Z_distribution_evolution}). At $z=0.45$, they contain metals at least as often as the observed absorbers (bottom panels of Figure~\ref{fig:Z_M_dist_eta}). At $z=2.8$, the comparison at low metallicity is limited by the upper limits, which we count as measurements and which make up three quarters of the observed values below $\log(Z/Z_\odot)=-2.8$. Almost all absorbers at low redshift, and about 70 per cent at $z\sim2.8$, lie above $\log(Z/Z_\odot)=-2.8$, both in the observations and in our canonical run.

Our models do not produce the most metal-rich absorbers. At low redshift, more than half of the observed absorbers lie above $\log(Z/Z_\odot)=-1.5$, and many lie above $-1$. In our four wind models, no mock absorber reaches $-1$ at $z = 0.45$, and fewer than one per cent reach $-1.5$ at $z \sim 2.8$. These metal-rich absorbers most likely probe the CGM, the gas around galaxies that their outflows have enriched. In the hydrodynamical simulation, the gas indeed becomes more metal-rich towards the centres of halos (Appendix~\ref{sec:appendix_cgm_radial}). Our model has no such metal-rich CGM. It spreads the metals of each galaxy evenly over its bubble, so the gas close to a galaxy is no more metal-rich than the rest of the bubble. Most of our mock absorbers at $z=0.45$ do lie close to halos, but they cannot become as metal-rich as the observed ones. The lack of AGN feedback in \texttt{GRUMPY} may also contribute, because the galaxies of massive halos no longer eject metals in our model (Section~\ref{sec:enriched_igm}).

The metallicities of the mock absorbers also depend on our assumption that the gas on the metallicity grid is uniform (Section~\ref{sec:eulerian_igm}). If the gas followed the dark matter instead, a bubble would mix its metals with more gas where the strong absorbers arise, and these absorbers would become even more metal-poor, by at least a factor of five at $z=0$.

\section{Discussion}\label{sec:discussions}
In this section, we build a simple model from closed-form relations to interpret our numerical or semi-analytical results and to validate our approach. We combine halo-population statistics (the halo mass function, the halo occupation fraction and the SMHM relation) with calibrated outflow and metal-yield scaling relations to reconstruct the IGM metallicity field and its distribution, and we compare them with the results of our runs. This is an independent check that the trends of Section~\ref{sec:results} follow from the physics of the model and not from artefacts of our numerical set-up, such as the limited number and mass resolution of the simulated halos, the size of the grid cells and the discrete timesteps of the coupled run. This model, however, describes only a single snapshot. Our on-the-fly \texttt{GRUMPY} runs follow the whole enrichment history of the IGM, so they also show when, where and by which halos the metals were ejected.

\subsection{Halo and Galaxy Population Model}\label{sec:pop_model}

We first describe the galaxy population with standard halo-based ingredients, a halo mass function (HMF), a halo occupation fraction (HOF) and the SMHM relation, and check that they reproduce the abundance and the stellar masses of the \texttt{GRUMPY} catalogue at $z=0$.

We use these priors to build two realizations. The \emph{finite-resolution} realization uses the same 7198 halos at $z=0$ as the \texttt{GRUMPY} run (same final-snapshot halo masses and positions), and assigns them stellar masses and wind properties from the analytical calibration. It leaves out the bubbles of galaxies that have merged, which hardly change the metallicity distribution of the \texttt{GRUMPY} grids. The \emph{infinite-resolution} realization instead samples halos directly from the HMF+HOF model down to masses below the DMO resolution threshold, approximating the limit of an infinitely resolved collisionless simulation. Because these synthetic halos have no particle-tracked positions, their spatial locations are assigned by sampling from the underlying dark matter density field. Specifically, we deposit the DMO particles onto the same grid using the CIC scheme, compute the local overdensity $\delta = \rho/\bar{\rho} - 1$ in each cell, and draw galaxy positions from the discrete probability distribution $p_i \propto 1 + \delta_i$. With this simple weighting, halos are placed preferentially in the overdense regions of the cosmic web, as expected from gravitational bias.

For the HMF, we adopt the \citet{Tinker.etal.2008} form, expressed per decade of halo mass, ${\rm d}n/{\rm d}\log M_h$.
For the HOF, we use a smooth logistic transition,
\begin{equation}
f_{\rm occ}(M_h)=\frac{1}{1+\exp\!\left[-k(M_h-x_0)\right]},
\end{equation}
which removes galaxies from low-mass halos and approaches unity at high mass. We use $x_0=2.5\times10^9\,M_\odot$ and $k=2\times10^{-9}\,M_\odot^{-1}$, so that half of the halos with $M_h=x_0$ host a galaxy. This is a simple approximation to the occupation fraction of \citet{Benitez-Llambay.Frenk.2020}, in which no halo below $M_{200}\sim3\times10^8\,M_\odot$ hosts a galaxy and every halo above $5\times10^9\,M_\odot$ does. We then assign stellar masses using the \citet{Behroozi.etal.2010} SMHM relation.

\begin{figure*}
    \centering \includegraphics[width=\textwidth]{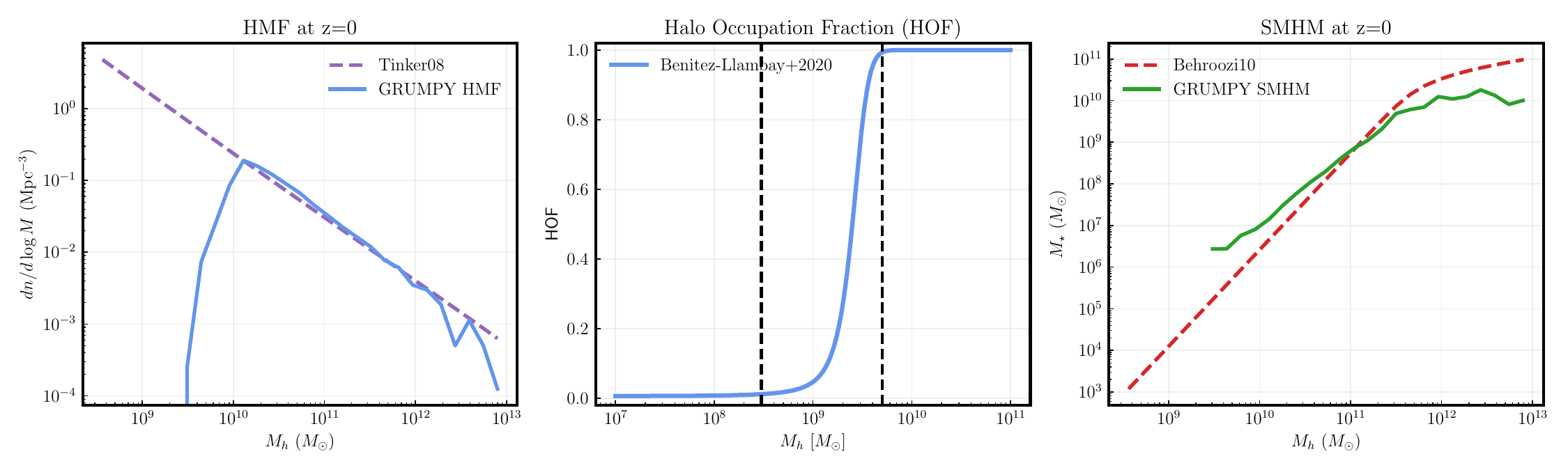}
\caption{
Consistency checks for the analytical population model at $z=0$. \emph{Left}: halo mass function from the \texttt{GRUMPY} catalogue compared with the \citet{Tinker.etal.2008} prediction. \emph{Middle}: adopted halo occupation fraction, implemented as a smooth logistic transition between non-hosting and hosting halos. \emph{Right}: median \texttt{GRUMPY} stellar--halo mass relation compared with the \citet{Behroozi.etal.2010} mapping used in the analytical realizations. These three ingredients set the halo abundance and stellar-mass priors for the subsequent analytical metal-enrichment model.
}
    \label{fig:analytic_rel}
\end{figure*}

Figure~\ref{fig:analytic_rel} summarizes these calibration checks. The left panel compares the \texttt{GRUMPY} halo abundance with \citet{Tinker.etal.2008}, the middle panel shows the adopted HOF transition, and the right panel compares the median \texttt{GRUMPY} SMHM relation against \citet{Behroozi.etal.2010}. These relations define the halo and stellar-mass priors of our analytical model.

\subsection{Outflow and Metal Model}\label{sec:outflow_calib}

Next, we need the ejected gas and metal masses as functions of stellar mass. We calibrate these relations directly on the \texttt{GRUMPY} galaxies that exist at the final snapshot. For each galaxy we take the cumulative gas outflow mass, $M_{g,\rm out}$, integrated over its full assembly history, and the metal mass held by its bubble, $M_{Z,h}$. The latter is the mass of the metals that the galaxy has ejected minus the mass of those that have been re-accreted (Section~\ref{sec:bubbles}), so it is the metal mass that the bubble adds to the grid.

We fit both $M_{g,\rm out}(M_\star)$ and $M_{Z,h}(M_\star)$ with the same broken power-law form,
\begin{equation}
Y(M_\star)=A\left(\frac{M_\star}{M_b}\right)^\alpha
\left[1+\left(\frac{M_\star}{M_b}\right)^s\right]^{(\beta-\alpha)/s},
\end{equation}
where $Y$ denotes either $M_{g,\rm out}$ or $M_{Z,h}$. This simple, smooth form can be evaluated on both realizations, on the finite catalogue to check its consistency with \texttt{GRUMPY} at the final snapshot, and on the infinite catalogue to extend the enrichment to unresolved low-mass halos.

\begin{figure*}
    \centering \includegraphics[width=\textwidth]{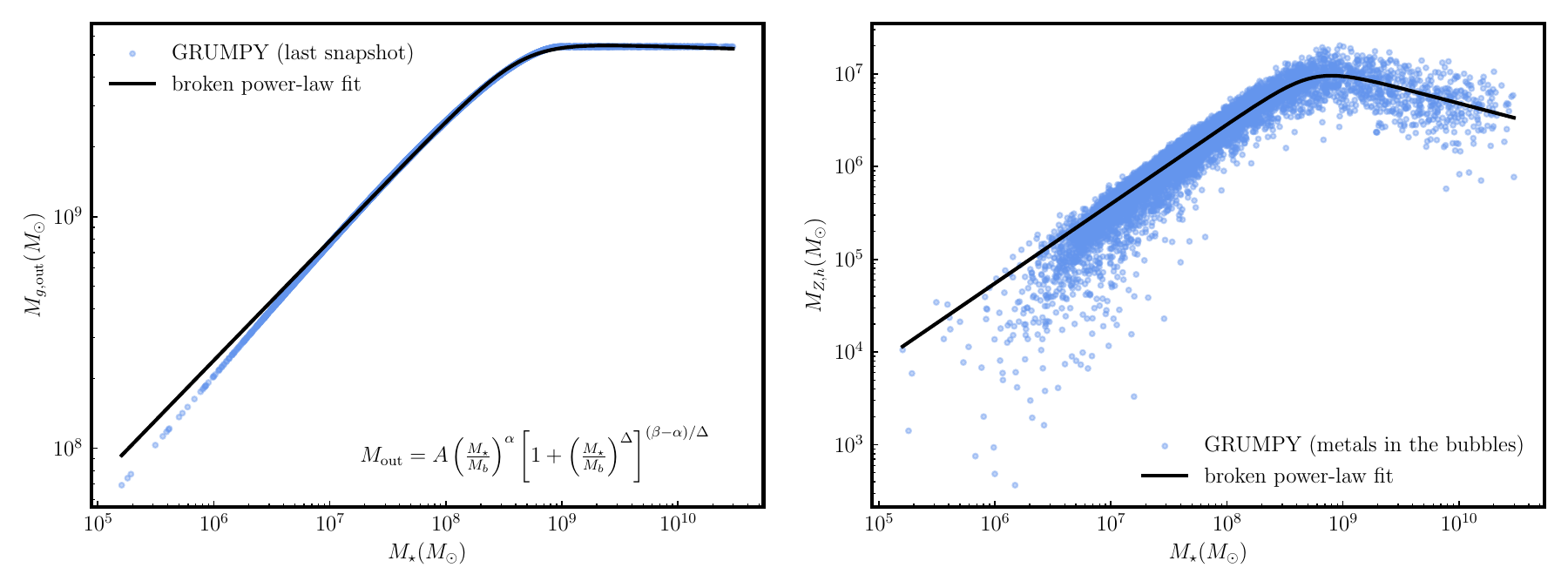}
\caption{
Broken power-law fits to the outflows of the \texttt{GRUMPY} galaxies. \emph{Left}: cumulative gas outflow mass $M_{g,\rm out}$ versus stellar mass at the last snapshot, with fitted broken power law. \emph{Right}: metal mass held by the wind bubble of each galaxy at the last snapshot, $M_{Z,h}$ (the metals ejected minus those re-accreted), fitted with the same functional form. These fits give the gas and metal content of the bubbles as functions of $M_\star$ in the analytical model.
}
    \label{fig:MgoutMZfit}
\end{figure*}

Figure~\ref{fig:MgoutMZfit} shows the resulting calibrations. The left panel gives the gas outflow fit and the right panel gives the fit of the metal mass in the bubbles. Above $M_\star\simeq10^9\,M_\odot$ this mass decreases with stellar mass, because these galaxies no longer eject metals but still re-accrete them. In the analytical model, these two fits give the gas and metals of a bubble as functions of the stellar mass of its galaxy, which allows us to compare the finite- and infinite-resolution realizations.

\subsection{Effect of Halo Mass Resolution}\label{sec:resolution}

With these fits, we deposit the metals on a three-dimensional grid identical to that of the \texttt{GRUMPY} runs, with $256^3$ cells over the same $25\,{\rm cMpc}/h$ periodic box, so a cell is $L_{\rm cell}\approx 97.7\,{\rm ckpc}/h$ wide. Each cell starts with the same uniform gas mass as in the \texttt{GRUMPY} runs (Equation~\eqref{eq:Mgas_cell}). Any differences between the analytical and the \texttt{GRUMPY} metallicity fields therefore come only from the population and enrichment model, not from the resolution of the grid or the size of the volume. Each galaxy deposits the metals of its bubble and its ejected gas around its centre with either the diffusion-edge or the sharp-edge kernel, with the same radial weights as in the \texttt{GRUMPY} runs. In both cases, the deposited masses are normalized so that each source keeps its total $M_{Z,h}$ and $M_{g,\rm out}$.

\begin{figure*}
    \centering \includegraphics[width=\textwidth]{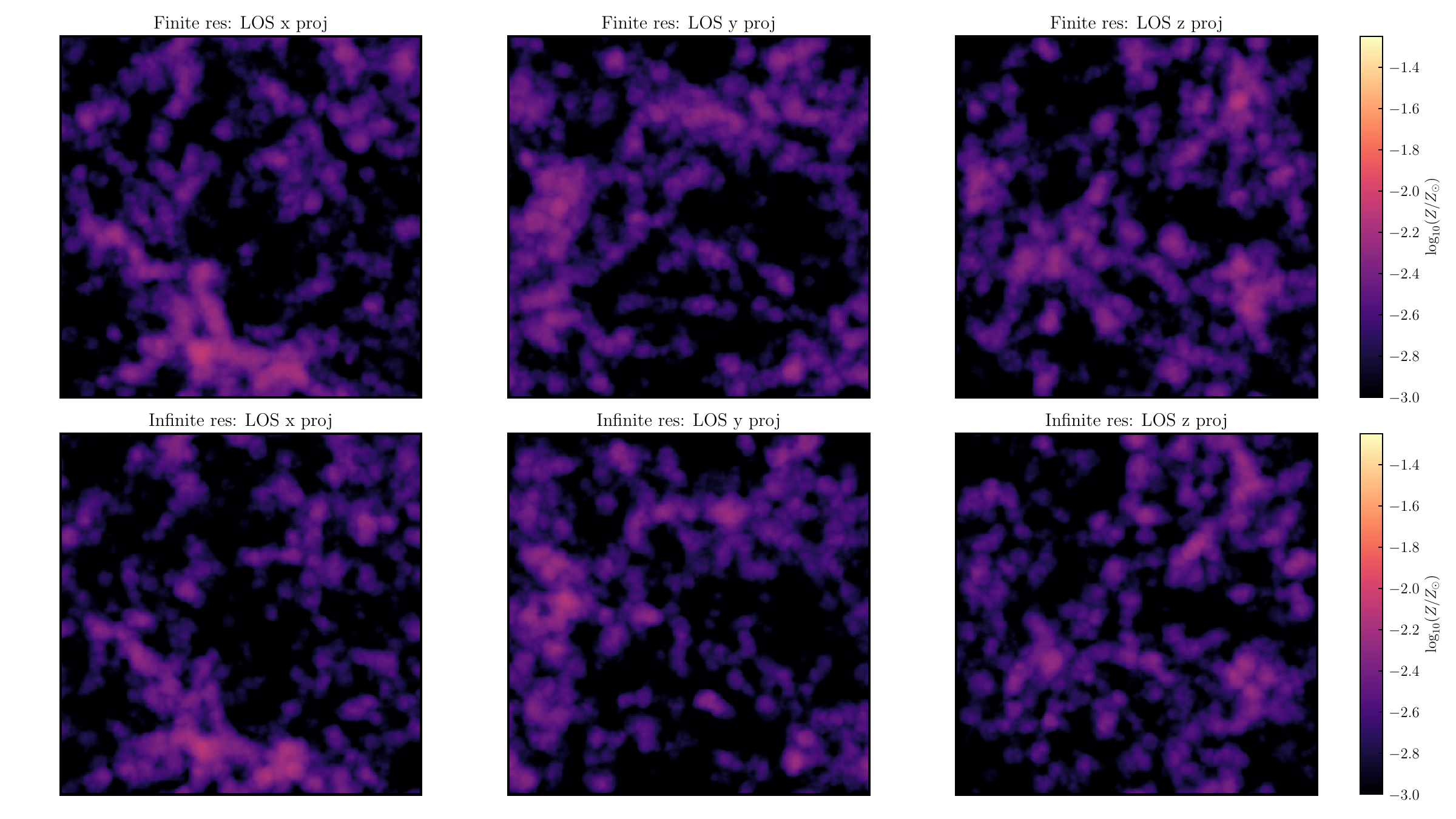}
\caption{
Projected metallicity maps from the analytical realizations. Top row: finite-resolution catalogue realization. Bottom row: infinite-resolution realization obtained from HMF+HOF sampling. Columns show projections along $x$, $y$, and $z$. Colours indicate $\log(Z/Z_\odot)$. The two rows use the same enrichment model and differ only in the sampling of the halos.
}
    \label{fig:analytical_realization_LOS}
\end{figure*}

Figure~\ref{fig:analytical_realization_LOS} shows projected metallicity maps of the two realizations, with finite resolution in the top row and infinite resolution in the bottom row. Because the total mass in collapsed halos is fixed, adding dwarf halos takes mass away from the most massive halos, and the maps change accordingly. In the finite-resolution case, with few dwarf halos, the metals are concentrated in metal-rich, dense regions around massive galaxies, while in the infinite-resolution case many dwarf halos spread metals over a larger volume, and the map is smoother.

\subsection{\texorpdfstring{A Monte Carlo Model for the Metallicity PDF}{A Monte Carlo Model for the Metallicity PDF}}
\label{sec:analytical_stats}

We now compare the metallicity PDFs of the analytical realizations with those of the \texttt{GRUMPY} grids. This tests whether the calibrated population and outflow model reproduces the $Z$ distribution of the grid, and it separates two effects, (i) how well the finite catalogue reproduces the \texttt{GRUMPY} grid, and (ii) the additional enrichment by unresolved low-mass halos in the infinite-resolution realization.

\begin{figure*}
    \centering \includegraphics[width=\textwidth]{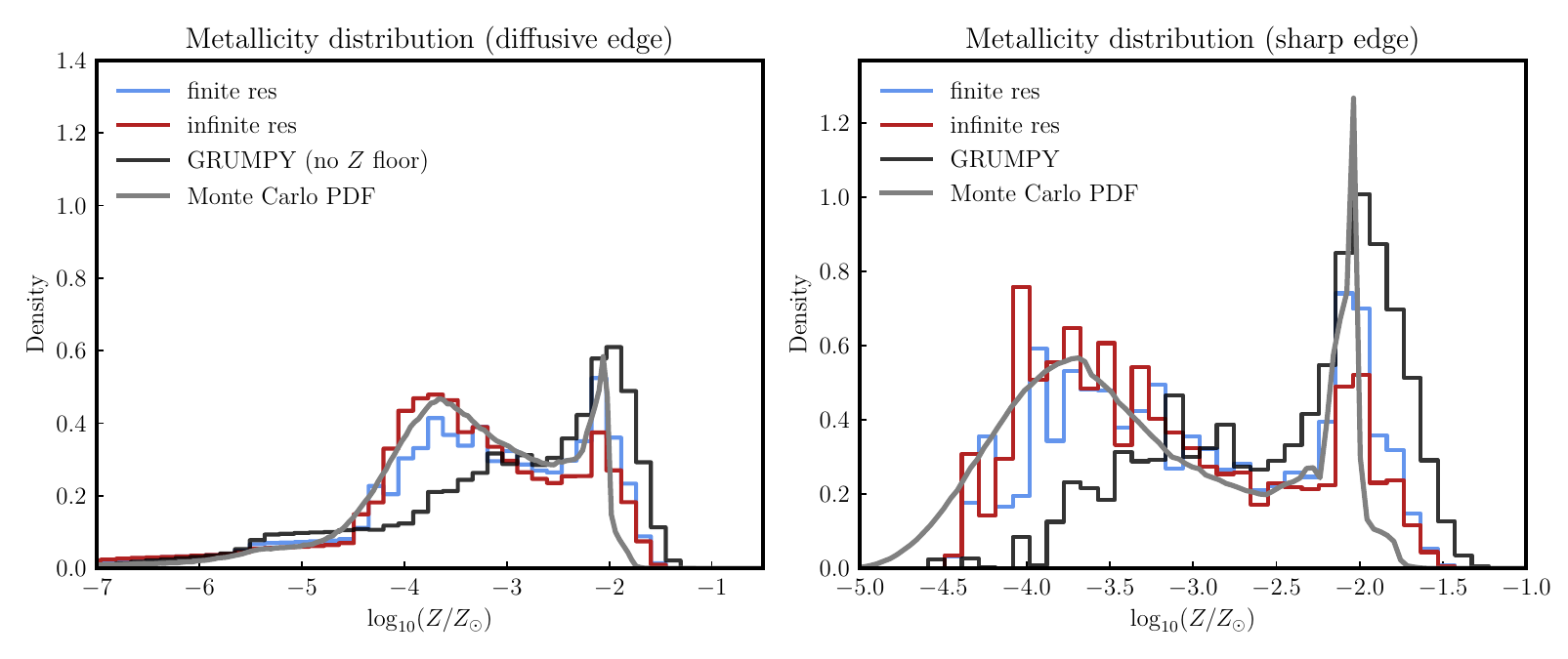}
\caption{
Metallicity PDFs at $z=0$ of the analytical realizations, the \texttt{GRUMPY} grids and the Monte Carlo PDF. \emph{Left}: diffusion-edge kernel; finite-resolution (blue) and infinite-resolution (red) realizations, the \texttt{GRUMPY} diffusion-edge run (black) and the Monte Carlo PDF for the same kernel (grey). \emph{Right}: the same for the sharp-edge kernel. No metallicity floor is applied, so the distributions extend to very low $Z$; the right panel shows $-5<\log(Z/Z_\odot)<-1$. The grey curves are computed from the HMF, HOF and SMHM and the fitted outflow relations alone (Section~\ref{sec:analytical_stats}), with the bubbles placed at random so that they can overlap. Their narrow peak at $\log(Z/Z_\odot)\approx-2.0$ is a caustic at the maximum of $Z_b(M_h)$, where ${\rm d}Z_b/{\rm d}M_h=0$ and a wide range of halo masses gives the same bubble metallicity.}

    \label{fig:analytical_comparison}
\end{figure*}

We also compute the metallicity PDF with a Monte Carlo calculation, without a grid or a catalogue of galaxies. It uses the same ingredients as the realizations. The HMF, HOF and SMHM of Section~\ref{sec:pop_model} give the number density of galaxies and their stellar masses as functions of halo mass, Equation~\eqref{eq:Rwind_Mstar} gives their wind radii, and the fits of Section~\ref{sec:outflow_calib} give the gas mass that they eject and the metal mass that their bubbles hold. The only additional assumption is that the bubbles are placed at random. The grey curves in Figure~\ref{fig:analytical_comparison} show this Monte Carlo PDF for the two kernels.

To compute it, we map halo mass to bubble metallicity,
\begin{equation}
Z_b(M_h)=\frac{M_{Z,h}(M_h)}{\rho_b V_w(M_h)+M_{g,\rm out}(M_h)},
\end{equation}
with $V_w=(4\pi/3)R_{\rm wind}^3$ and $\rho_b=\Omega_b\rho_{\rm crit,0}$. This is the metallicity inside a single sharp-edged bubble, in which the metals of the bubble are mixed with the ejected gas and with the IGM gas that the bubble contains. The differential filling contribution is
\begin{equation}
\frac{{\rm d}Q}{{\rm d}\log M_h}=V_w(M_h)\,f_{\rm occ}(M_h)\,\frac{{\rm d}n}{{\rm d}\log M_h},
\end{equation}
and its integral over halo mass, $Q$, is the summed volume of all bubbles in units of the volume of the box. If the bubbles did not overlap, $Q$ would be the enriched fraction of the volume, and the PDF would be the histogram of $\log Z_b$ weighted by ${\rm d}Q$. In our model, however, $Q=1.33$ for the sharp edge, so the bubbles together are larger than the box and must overlap.

If the bubbles are placed at random, the number $N$ of bubbles that cover a given point follows a Poisson distribution with mean $Q$,
\begin{equation}
P(N)=\frac{Q^N}{N!}\,e^{-Q},
\label{eq:poisson_overlap}
\end{equation}
and each of these bubbles belongs to a halo of mass $M_h$ with probability $({\rm d}Q/{\rm d}\log M_h)/Q$, that is, in proportion to the volume filled by the bubbles of such halos. For the sharp edge, a fraction $e^{-Q}$, or 27 per cent, of the volume lies in no bubble, and 52 per cent of the enriched volume lies in two or more bubbles. Where bubbles overlap, their metals and their ejected gas add up, so that a point covered by the bubbles $i=1,\dots,N$, at distances $r_i$ from their centres, has
\begin{equation}
Z=\frac{\sum_i M_{Z,h,i}\,\mathcal{K}_i(r_i)}{\rho_b+\sum_i M_{g,{\rm out},i}\,\mathcal{K}_i(r_i)},
\label{eq:Z_overlap}
\end{equation}
where $\mathcal{K}_i$ is the kernel of bubble $i$ (Equation~\eqref{eq:fermi_kernel}), normalized so that each bubble deposits exactly the metals that it holds, $M_{Z,h,i}$, and the gas that its galaxy has ejected, $M_{g,{\rm out},i}$. For the sharp edge the kernel is uniform inside the bubble, so a point covered by a single bubble has $Z=Z_b$. For the diffusion edge it falls off smoothly around $R_{\rm wind}$ and is cut at $R_{\rm wind}+8D$, as on the grid (Section~\ref{sec:eulerian_igm}), and we use the volume inside this radius to compute $Q$. The metallicity of a point then also depends on its distance from each bubble centre, and the outer parts of the bubbles give a long tail to low $Z$.

We evaluate this distribution by Monte Carlo sampling of $2\times10^6$ enriched points. For each point, we draw the number $N\geq1$ of bubbles that cover it from Equation~\eqref{eq:poisson_overlap}, and a halo mass for each of these bubbles in proportion to the volume that bubbles of that mass fill. For the diffusion edge, we also place the point at a random position inside each bubble, which sets its distance $r_i$ from the bubble centre. Equation~\eqref{eq:Z_overlap} then gives the metallicity of the point, and the grey curves in Figure~\ref{fig:analytical_comparison} are the histograms of $\log Z$ of all points. As for the grids, the unenriched volume, where $N=0$, is left out. When the galaxies of the infinite-resolution realization are moved to random positions, its PDFs become very close to the Monte Carlo ones, so the Monte Carlo PDF describes randomly placed bubbles well. Overlap also moves the broad peak of the sharp-edge PDF to higher metallicity, where the realizations peak as well, because many points inside the large and dilute bubbles of massive halos also lie inside a second bubble.

Figure~\ref{fig:analytical_comparison} compares these distributions for the two kernels. With the diffusion edge (left), the realizations and \texttt{GRUMPY} cover the same range of metallicities. With the sharp edge (right), all curves share the narrow peak at $\log(Z/Z_\odot)\approx-2.0$. For both kernels, however, the finite-resolution realization puts more volume than \texttt{GRUMPY} near $\log(Z/Z_\odot)\approx-3.8$ and less in the narrow peak. Since this realization contains the same halos at $z=0$ as the \texttt{GRUMPY} run, the difference comes mainly from the SMHM relation. The \citet{Behroozi.etal.2010} relation gives the most massive halos several times more stellar mass than our \texttt{GRUMPY} galaxies, and so larger and more dilute bubbles. If we instead give each halo the stellar mass of its \texttt{GRUMPY} galaxy, the finite-resolution realization agrees much better with \texttt{GRUMPY}. In both panels the grey curves follow the infinite-resolution realizations well, and much better than they would if overlap were ignored. Most of the remaining difference, at the narrow peak, comes from the clustering of the galaxies, which makes their bubbles overlap more than random placement does. The Monte Carlo PDF (grey curves) has two peaks, which have different origins.

The first peak comes from the halo mass function combined with our bubble model. Only the bubbles of halos with $M_h\sim10^{12}$--$10^{13}\,M_\odot$ have metallicities near this peak, and these halos fill about 40 per cent of the volume of all bubbles. Halos near $M_h\sim10^{12}\,M_\odot$ therefore fill a large part of the enriched volume with metals at $\log(Z/Z_\odot)\approx-4.0$, or $-3.7$ once overlap with other bubbles is included, and this volume piles up in the peak. Appendix~\ref{sec:appendix_z_peak} shows this mass range and its share of the bubble volume.

The second peak, near $\log(Z/Z_\odot)\approx-2.0$, has a more mathematical origin. It is a singularity in the mapping from halo mass to bubble metallicity. The bubble metallicity $Z_b(M_h)$ rises steeply at low $M_h$ and turns over at higher masses. Near the maximum of this relation, $\mathrm{d}Z_b/\mathrm{d}M_h\rightarrow 0$, so the Jacobian of the transformation from the $M_h$ distribution to the $Z_b$ distribution diverges, and the PDF has a sharp pile-up (a caustic). Ignoring overlap, this change of variables gives
\begin{equation}
\frac{{\rm d}Q}{{\rm d}\log Z_b}=\sum_i\frac{{\rm d}Q/{\rm d}\log M_h}{\left|{\rm d}\ln Z_b/{\rm d}\ln M_h\right|},
\label{eq:caustic}
\end{equation}
where the sum runs over the halo masses whose bubbles have the metallicity $Z_b$, and both derivatives are evaluated at these masses. Because $Z_b$ depends on halo mass only through the stellar mass,
\begin{equation}
\frac{{\rm d}\ln Z_b}{{\rm d}\ln M_h}=\frac{{\rm d}\ln M_\star}{{\rm d}\ln M_h}\left[\frac{{\rm d}\ln M_{Z,h}}{{\rm d}\ln M_\star}-\frac{{\rm d}\ln\left(\rho_bV_w+M_{g,\rm out}\right)}{{\rm d}\ln M_\star}\right].
\label{eq:dZb_dMh}
\end{equation}
The bubble metallicity therefore rises with halo mass as long as the metal mass of the bubble grows faster than its gas mass. Above a stellar mass of a few $10^8\,M_\odot$, the metal mass levels off and then decreases (Figure~\ref{fig:MgoutMZfit}), because the winds become weak while the galaxy keeps re-accreting metals from its bubble. The bubble itself keeps growing, so $Z_b$ falls. At the turnover, near $M_h\sim10^{11}\,M_\odot$, the bracket in Equation~\eqref{eq:dZb_dMh} vanishes and Equation~\eqref{eq:caustic} diverges. A broad range of halo masses therefore gives nearly the same bubble metallicity, near $\log(Z/Z_\odot)\approx-2.0$. The position of this peak is set by how the fitted outflows and wind radii behave at high halo mass.

The first peak exists only because the bubbles of massive galaxies keep growing after their winds stop. Galaxies above $M_\star\simeq10^9\,M_\odot$ no longer eject gas or metals, but in our model their supernovae still push the shell (Section~\ref{subsec:wind_radius}). If the supernovae stopped pushing these bubbles once the winds stop, the bubbles would stay smaller and therefore more metal-rich. They would no longer contribute to the low-metallicity peak. The second peak would remain, because $Z_b$ would still have a maximum near $M_h\sim10^{11}\,M_\odot$. The first peak would also change if \texttt{GRUMPY} included AGN feedback, because AGN-driven outflows would add metals to the large and dilute bubbles of massive galaxies.

The agreement between the Monte Carlo PDF and the realizations shows that the metallicity distribution is largely set by a few ingredients, namely $M_{g,\rm out}(M_\star)$, $M_{Z,h}(M_\star)$, the HMF, the HOF, the SMHM relation and $R_{\rm wind}(M_\star)$. The differences between the curves come mainly from four effects, the diffusion of metals (diffusion versus sharp edge), how far down in mass the halos are included, the SMHM relation, and the clustering of the bubbles.

The Monte Carlo model also explains why the IGM metallicity in our runs has a maximum. The second peak of the Monte Carlo PDF at $\log(Z/Z_\odot)\approx-2.0$ marks the highest metallicity of a single bubble in our model, and overlapping bubbles reach $\log(Z/Z_\odot)\approx-1.5$. The higher metallicities seen in the hydrodynamical simulation and in the observed absorbers would need metals that are not spread evenly over the bubble, or more metals from massive galaxies. In the hydrodynamical simulation, the gas becomes more metal-rich towards the centres of halos (Appendix~\ref{sec:appendix_cgm_radial}), and the most metal-rich observed absorbers most likely probe such circumgalactic gas (Section~\ref{sec:mock_los}). Our bubbles contain no metal-rich CGM, because they spread the metals of each galaxy evenly. They also lack the metals that AGN-driven outflows would carry out of massive galaxies, which drive no winds in our model. Reproducing these metallicities would require a model of how the metallicity varies inside a bubble, and AGN feedback in \texttt{GRUMPY}, which we leave to future work.

\section{Summary}\label{sec:summary}
We have presented a patchy metal enrichment model for the IGM, evolved on the fly within the \texttt{RAMSES} DMO + \texttt{GRUMPY} semi-analytical pipeline. Our main results are the following.

\begin{itemize}

    \item We evolve a $256^3$ Eulerian metal grid. Metals are deposited with spherically symmetric kernels, including a Fermi--Dirac diffusion-edge kernel cut at the probing radius $R_{\rm probe}=R_{\rm wind}+N_\sigma D$ (by default $D=50\,\mathrm{kpc}$ and $N_\sigma=8$). Each halo carries a persistent bubble that follows its trajectory, so the metal mass is conserved exactly. The local IGM metallicity is sampled within $r_{200}$ and given to the accreted gas, whose metals are removed from the grid. This closes the enrichment loop. We use runs with a $\log(Z/Z_\odot)=-3$ floor motivated by Population~III pre-enrichment and runs without a floor (with only a numerical floor at $\log(Z/Z_\odot)=-40$), which show how the floor shapes the low-$Z$ tail of the IGM metallicity distribution.

    \item The model reproduces the main features of the distribution of metals in a hydrodynamical simulation run from the same initial conditions, with enriched filaments and nodes, underdense voids and a very patchy enrichment, at a fraction of the computational cost. Each galaxy is surrounded by its own wind bubble as soon as it starts to eject metals, so the typical halo sits in gas with about one per cent of the solar metallicity at every redshift. The hydrodynamical simulation also has metal-rich gas that \texttt{GRUMPY} lacks, part of it circumgalactic. Our bubbles spread the metals of each galaxy evenly, so they contain no metal-rich circumgalactic gas. Outflows driven by AGN, which the hydrodynamical simulation includes and \texttt{GRUMPY} does not, may also explain part of the missing metal-rich gas. With $K$ chosen so that the sharp-edge run matches the volume fraction enriched above $\log(Z/Z_\odot)=-2.8$ in the hydrodynamical simulation at $z=0$ (28.1 per cent), the enriched volume of the hydrodynamical simulation lies between those of our two runs up to $z\approx4$. The sharp-edge run enriches the volume later, because its galaxies form their stars later, and the diffusion-edge run earlier, because metals also mix across the edges of its bubbles.

    \item For classical dwarfs ($M_\star\sim10^6$--$10^{10}\,M_\odot$), using our evolving $Z_{\rm IGM}$ raises the metallicity of almost every galaxy, by an amount that grows towards low mass. The shift is small compared with the scatter of the mass--metallicity relations, so the galaxies are still enriched mainly by their own stars, but it is systematic. It comes from accreted gas whose metallicity is typically a factor of four below the gas metallicity of the smallest galaxies. Trends with the large-scale environment, measured by the dark matter overdensity, are also weak.

    \item As expected, stronger mass loading lowers the metallicities of galaxies and raises the enrichment of the IGM. None of the wind models produces near-solar metallicities in the IGM, because the metals in our bubbles are fully mixed. The most metal-rich absorbers most likely probe the CGM, which our bubbles do not describe, so they cannot test the wind model directly. At low metallicities, the observed absorbers at $z=0.45$ are closest to our model with weaker winds, although this comparison depends on the upper limits and on our assumption of a uniform gas density. If the absorbers close to galaxies could be identified independently, for example from the positions of nearby galaxies, the remaining absorbers would constrain the wind model and the metallicity distribution of the IGM, which we leave to future work.

    \item We apply a Fluctuating Gunn--Peterson Approximation pipeline to $10{,}000$ random sightlines and compare the metallicities of the mock absorbers with those of observed absorbers of the same column density. At $z=0.45$, the mock absorbers contain metals at least as often as the observed ones, while at $z=2.8$ the comparison at low metallicity is limited by the observed upper limits, which we count as measurements. At both epochs, our models underpredict the high-metallicity tail. As with the metal-rich gas of the hydrodynamical simulation, one reason is that our bubbles are well mixed, so the gas close to a galaxy is no more metal-rich than the rest of its bubble, and another may be the missing AGN-driven outflows.

    \item A Monte Carlo model built from the \citet{Tinker.etal.2008} HMF, a logistic HOF, the \citet{Behroozi.etal.2010} SMHM relation, and broken-power-law outflow calibrations, with the wind bubbles placed at random so that they can overlap, reproduces the range and the main peak of the numerical metallicity PDFs. The Monte Carlo PDF has two peaks. The first comes from the halo mass function combined with the bubble model, for halos of about $10^{12}$--$10^{13}\,M_\odot$, and the second is a caustic near $\log(Z/Z_\odot)\approx-2.0$, where ${\rm d}Z_b/{\rm d}M_h\rightarrow 0$ at the maximum bubble metallicity. The first peak appears only because the bubbles of massive galaxies keep growing after their winds have stopped. It would disappear if the bubbles were driven by the ejected gas alone, while the second peak would remain. The metallicity distribution of the IGM is therefore set mainly by the outflows of galaxies and by the statistics of halos.

\end{itemize}

A modified version of \texttt{GRUMPY} that includes AGN feedback, and its predictions for the enrichment of the IGM, will be presented in future work.

\section*{Acknowledgements}
The simulations in this study were conducted using computational resources provided by Princeton Research Computing, which is supported by the Princeton Institute for Computational Science and Engineering (PICSciE) and the Office of Information Technology's High Performance Computing Center and Visualization Laboratory at Princeton University.

\section*{Data Availability}
The simulations were run on the Stellar cluster at Princeton University. Access to this data is available upon request to the corresponding author.

\bibliographystyle{mnras}
\bibliography{main}

\appendix

\section{Halo Mass Scale of the First \texorpdfstring{$Z_{\rm IGM}$}{ZIGM} PDF Peak}\label{sec:appendix_z_peak}

\begin{figure*}
    \centering
    \includegraphics[width=\textwidth]{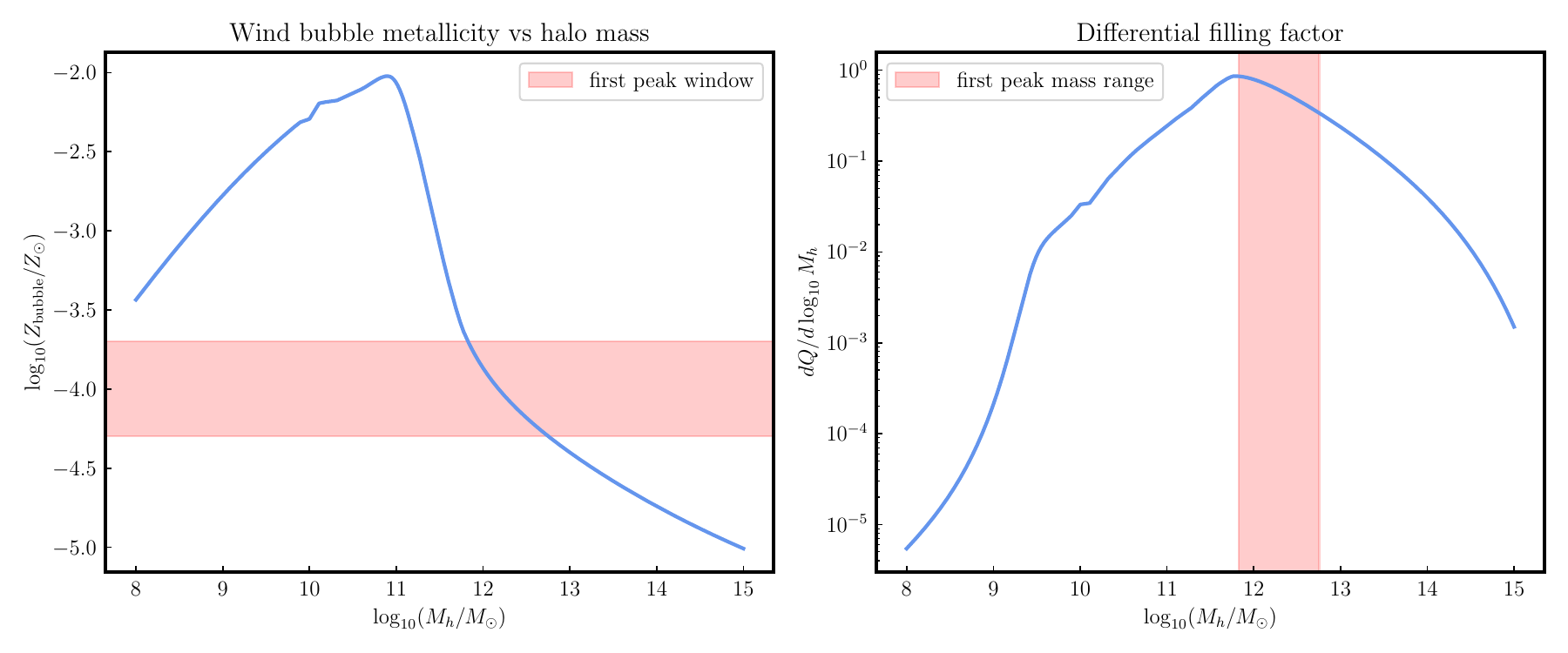}
    \caption{Halo masses that produce the first peak of the Monte Carlo $Z_{\rm IGM}$ PDF (right panel of Figure~\ref{fig:analytical_comparison}). \emph{Left}: bubble metallicity $Z_b$ as a function of halo mass $M_h$ (blue curve). The horizontal pink band marks the metallicity of the first peak, which only the declining part of the curve crosses. \emph{Right}: differential volume-filling factor $\mathrm{d}Q/\mathrm{d}\log M_h$. The vertical pink band marks the corresponding halo masses, whose bubbles fill about 40 per cent of the volume of all bubbles.}
    \label{fig:appendix_z_peak}
\end{figure*}

Figure~\ref{fig:appendix_z_peak} shows which halos produce the first peak of the Monte Carlo PDF (Section~\ref{sec:analytical_stats}), which lies at $\log(Z/Z_\odot)\approx-4.0$ when the bubbles do not overlap. The bubble metallicity $Z_b$ rises with halo mass up to a maximum at $M_h\sim10^{11}\,M_\odot$ and then falls (left panel). Even the smallest halos have bubbles that are more metal-rich than the first peak, so only halos of about $10^{12}$--$10^{13}\,M_\odot$ contribute to it. These halos fill about 40 per cent of the volume of all bubbles (right panel), and their bubble metallicity changes only slowly with mass, so this large volume piles up in a narrow range of metallicity. The position of the first peak therefore depends on the outflow model at $M_h\sim10^{12}\,M_\odot$, and the peak exists only because the bubbles of these halos keep growing after their winds have stopped (Section~\ref{sec:analytical_stats}).

\section{\texorpdfstring{Metallicity around Halos in the Hydrodynamical Simulation}{Metallicity around Halos in the Hydrodynamical Simulation}}\label{sec:appendix_cgm_radial}

\begin{figure}
    \centering
    \includegraphics[width=\columnwidth]{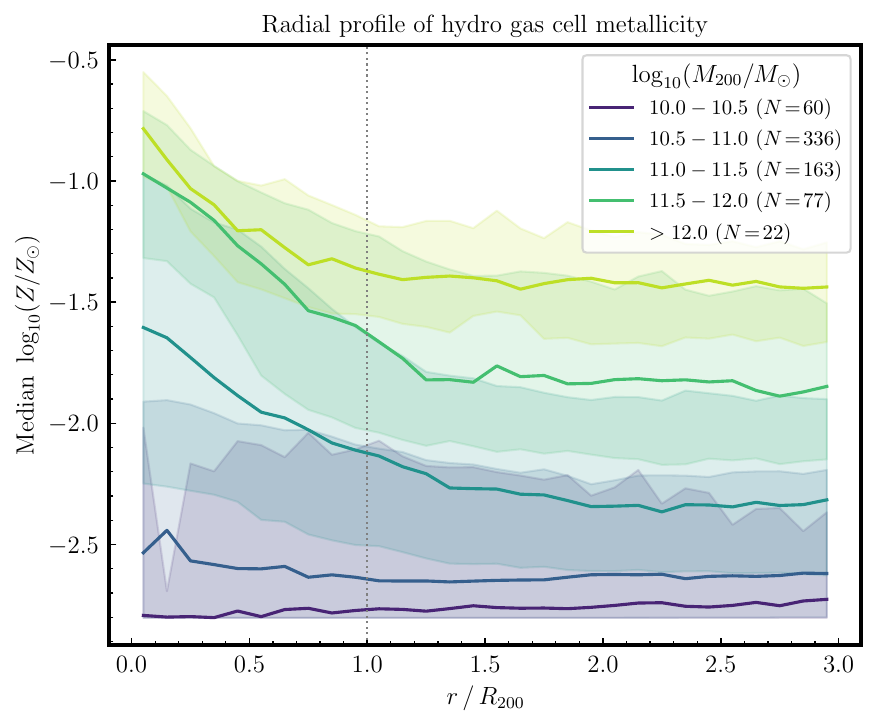}
    \caption{Median metallicity of the gas cells of the hydrodynamical simulation at $z=0$ as a function of the distance from the nearest halo centre, in units of $R_{200}$, for five bins of halo mass (purple to yellow for increasing $M_h$). The metallicity rises towards the centres of massive halos.}
    \label{fig:appendix_cgm_radial}
\end{figure}

The top panel of Figure~\ref{fig:Z_distribution_evolution} shows that the hydrodynamical simulation has more metal-rich gas than our \texttt{GRUMPY} runs, with a tail that extends to $\log(Z/Z_\odot)\approx-0.5$. Figure~\ref{fig:appendix_cgm_radial} shows the median metallicity of its gas at $z=0$ as a function of the distance from the nearest halo centre. The metallicity rises towards the halo centres and is higher around more massive halos, reaching $\log(Z/Z_\odot)\approx-1$ near the centres of halos above $10^{12}\,M_\odot$. Our model spreads the metals of each galaxy evenly over its bubble, so a single bubble cannot exceed $\log(Z/Z_\odot)\approx-2.0$, and overlapping bubbles reach about $-1.5$ (Section~\ref{sec:analytical_stats}). Our grid therefore contains no such metal-rich circumgalactic gas.

\section{\texorpdfstring{Dependence on the Wind Momentum}{Dependence on the Wind Momentum}}\label{sec:appendix_wind_K}

\begin{figure*}
    \centering
    \includegraphics[width=0.85\textwidth]{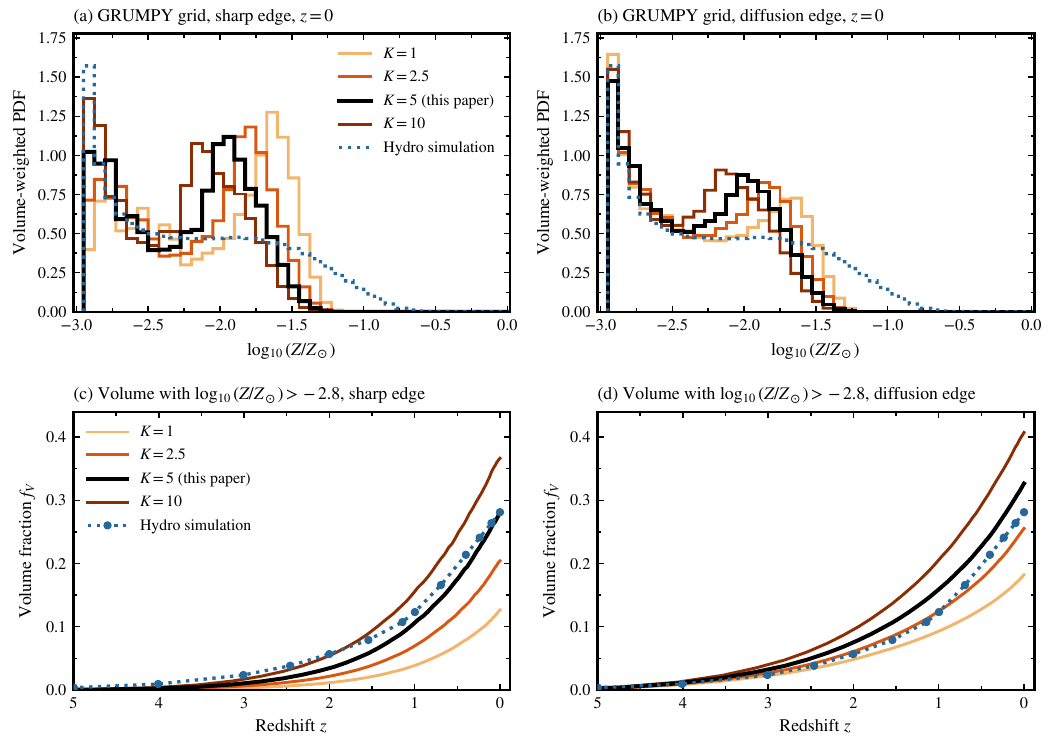}
    \caption{Dependence of the results on $K$, which scales the momentum of the winds. \emph{(a, b)} Volume-weighted metallicity PDFs of the \texttt{GRUMPY} grids at $z=0$ for the sharp edge and the diffusion edge, normalized as in Figure~\ref{fig:Z_distribution_evolution}. \emph{(c, d)} Volume fraction above $\log(Z/Z_\odot)=-2.8$ as a function of redshift for the same runs. Black lines show $K=5$, the value that we use in this paper. Blue dotted lines show the hydrodynamical simulation.}
    \label{fig:wind_K_test}
\end{figure*}

We tune $K$, which scales the momentum of the winds, so that the sharp-edge run has the same volume enriched above $\log(Z/Z_\odot)=-2.8$ at $z=0$ as the hydrodynamical simulation (Section~\ref{subsec:wind_radius}). Their agreement on this volume is therefore not a test of the model. To show how our results depend on this choice, we repeated both runs with $K=1$, 2.5 and 10 (Figure~\ref{fig:wind_K_test}). A larger $K$ gives larger bubbles, because $R_{\rm wind}\propto K^{1/4}$ (Equation~\eqref{eq:Rwind_Mstar}), so the same metals enrich more volume to a lower metallicity. From $K=1$ to $K=10$, the volume enriched above $\log(Z/Z_\odot)=-2.8$ grows by a factor of two to three, and the narrow peak of the distribution moves to lower metallicity by about 0.5 dex. No value of $K$ reproduces both the enriched volume and the metal-rich gas of the hydrodynamical simulation.

The galaxies and the mock absorbers depend less on $K$. With a smaller $K$, the bubbles are more metal-rich and the galaxies re-accrete more of their own metals, but the increase in their gas metallicity stays below the scatter of the mass--metallicity relation. For all values of $K$, the mock absorbers miss the most metal-rich observed ones (Section~\ref{sec:mock_los}).

\end{document}